\documentclass[sigconf]{aamas} 

\newif\ifshort
\shortfalse

\usepackage{balance} %

\makeatletter
\gdef\@copyrightpermission{
  \begin{minipage}{0.2\columnwidth}
   \href{https://creativecommons.org/licenses/by/4.0/}{\includegraphics[width=0.90\textwidth]{by}}
  \end{minipage}\hfill
  \begin{minipage}{0.8\columnwidth}
   \href{https://creativecommons.org/licenses/by/4.0/}{This work is licensed under a Creative Commons Attribution International 4.0 License.}
  \end{minipage}
  \vspace{5pt}
}
\makeatother

\setcopyright{ifaamas}
\acmConference[AAMAS 2027]{Proc.\@ of the 26th International Conference
on Autonomous Agents and Multiagent Systems (AAMAS 2027)}{3--7 May 2027}{Hanoi, Vietnam}{M.~Baldoni, F.~Fang, W.~Yeoh, N.~Yorke-Smith (eds.)}
\copyrightyear{2027}
\acmYear{2027}
\acmDOI{}
\acmISBN{}

\usepackage{iftex}
\usepackage{tabularx, multirow} %
\usepackage{graphicx, tikz} %
\usetikzlibrary{backgrounds,fit,shapes,shapes.geometric,arrows,arrows.meta,calc,positioning,decorations.markings,patterns.meta}
\tikzset{
myarc/.style={
 	-{Stealth[length=3mm,width=1.8mm]},line width=1pt
	}
}

\usepackage{verbatim} 
\usepackage{enumitem} 
\usepackage{color} 
\usepackage{booktabs}
\usepackage{threeparttable}
\usepackage{todonotes}
\usepackage{hyperref} 
\usepackage{cleveref}
\usepackage{caption,subcaption}
\usepackage[most]{tcolorbox}
\usepackage{pict2e}
\usepackage[table]{xcolor}   %

\definecolor{rulegrey}{gray}{0.7}   
\usepackage{xspace}
\usepackage{titlecaps}
\Addlcwords{the a an and but or nor for yet so in on at to by up off out over into with from near past is it its be as if vs via of}
\usepackage{multicol}

\usepackage[title]{appendix}
\usepackage{thm-restate}

\newcommand{\linkproof}[1]{%
    \hyperref[app:proof:#1]{$\star$}%
}

\newcommand{\toappendix}[1]{%
  \gappto{\appendixtext}{
    {#1}
   }
}

\newcommand{\prooftoappendix}[3]{%
  \gappto{\appendixtext}{
    \subsection{Proof of \Cref{#1}}\label{app:proof:#1}
    #2
    
    #3
  }
}
\newcommand{\appendixsection}[1]{%
  \gappto{\appendixtext}{
    \section{Additional Material for \Cref{#1}}
    \label{app:#1}
  }
}

\newcommand{\opentriangle}{%
  \raisebox{0.2pt}{\makebox[0.77778em]{%
    \setlength{\unitlength}{0.6em}%
    \linethickness{0.4pt}\roundjoin
    \begin{picture}(1,1)
    \polygon(0,0)(1,0)(1,1)
    \end{picture}%
  }}%
}\newenvironment{proofsketch}{\par
  \pushQED{\hfill \opentriangle}%
  \normalfont \topsep 12pt\relax
        {\textsc{Proof Sketch.}}
        \ignorespaces
}{%
  \popQED%
  \smallskip
}

\usepackage{algorithm}
\usepackage[noend]{algpseudocode}
\algrenewcommand\algorithmicrequire{\textbf{Input:}}
\newenvironment{varalgorithm}[2][bt!]
  {\algorithm[#1]\renewcommand{\thealgorithm}{#2}}
  {\endalgorithm}

\NewDocumentCommand{\cc}{ O{} O{} m }{\mbox{%
    \expandafter\ifx\expandafter\relax\detokenize{#2}\relax\else{#2-}\fi%
    \textsf{#3}%
    \expandafter\ifx\expandafter\relax\detokenize{#1}\relax\else{-#1}\fi%
    }\xspace}
\newcommand{\DeclareComplexityLowerBound}[1]{%
  \expandafter\newcommand\csname #1\endcsname{\cc{#1}}%
  \expandafter\newcommand\csname #1h\endcsname{\cc[hard]{#1}}%
  \expandafter\newcommand\csname #1hness\endcsname{\cc[hardness]{#1}}%
  \expandafter\newcommand\csname #1c\endcsname{\cc[complete]{#1}}%
  \expandafter\newcommand\csname #1cness\endcsname{\cc[completeness]{#1}}%
}
\newcommand{\DeclareComplexityLowerBoundParam}[2]{%
  \expandafter\newcommand\csname #1\endcsname[1][#2]{\cc{#1[##1]}}%
  \expandafter\newcommand\csname #1h\endcsname[1][#2]{\cc[hard]{#1[##1]}}%
  \expandafter\newcommand\csname #1hness\endcsname[1][#2]{\cc[hardness]{#1[##1]}}%
  \expandafter\newcommand\csname #1c\endcsname[1][#2]{\cc[complete]{#1[##1]}}%
  \expandafter\newcommand\csname #1cness\endcsname[1][#2]{\cc[completeness]{#1[##1]}}%
}
\newcommand{\DeclareComplexityUpperBound}[1]{
  \expandafter\newcommand\csname #1\endcsname{\cc{#1}}%
}

\DeclareComplexityLowerBound{NP}
\DeclareComplexityLowerBound{coNP}
\DeclareComplexityLowerBoundParam{W}{1}
\DeclareComplexityLowerBoundParam{coW}{1}
\DeclareComplexityUpperBound{FPT}
\DeclareComplexityUpperBound{XP}
\newcommand{\Poly}{\cc{P}}

\newcommand{\ascore}{\ensuremath{\mathrm{AScore}}}

\newcommand{\MM}{\mathsf{MM}}
\newcommand{\Cpl}[1][\alpha]{\mathsf{Cpl}^{#1}}

\newcommand{\str}{\mathrm{str}}

\newcommand{\probName}[1]{\textsc{#1}\xspace}
\newcommand{\BalancedSat}{\probName{$2$\nobreakdash-Balanced $3$\nobreakdash-SAT}}

\newcommand{\EP}[3]{
	\smallskip
	\begin{center}
		{%
			\begin{tabularx}{1.0\columnwidth}{@{\hspace{2pt}}Ll@{\hspace{2pt}}}
				\toprule
				\multicolumn{2}{c}{\textsc{#1}} \\
				\midrule
				{\bf Given:}& \parbox[t]{0.79\columnwidth}{#2\vspace*{1mm}} \\
				{\bf Question:}& \parbox[t]{0.79\columnwidth}{#3\vspace*{.5mm}} \\ 
				\bottomrule
			\end{tabularx}
		}
	\end{center}
	\smallskip
}

\AtEndPreamble{%
    \theoremstyle{acmplain}
    \newtheorem{observation}[theorem]{Observation}
    \Crefname{observation}{Observation}{Observations}
    \newtheorem{claim}[theorem]{Claim}
    \Crefname{claim}{Claim}{Claims}
}

\newenvironment{claimproof}[1]{\par\noindent\textit{Proof.}\space#1}{\hfill $\lhd$\bigskip}
\newcommand{\proofsubparagraph}[1]{\medskip\noindent{\emph{#1}}}

\newcommand{\OMIT}[1]{}

\usepackage{mathrsfs}
\usepackage{nicefrac}

\newcolumntype{L}{>{\raggedright\arraybackslash}X}
\newcolumntype{R}{>{\raggedleft\arraybackslash}X}
\newcolumntype{C}{>{\centering\arraybackslash}X}

\definecolor{dunkelblau}{rgb}{0.066, 0.19, 0.33}
\definecolor{hell}{rgb}{0.98, 0.96, 0.96}
\definecolor{rosa}{rgb}{0.7, 0.5, 0.7}
\definecolor{hellblau}{rgb}{0.8, 0.9, 0.9}
\definecolor{orange}{rgb}{1, 0.75, 0.4}

\newcommand{\ol}[1]{\overline{#1}}
\newcommand{\ola}[1]{\overleftarrow{#1}}
\newcommand{\ora}[1]{\overrightarrow{#1}}
\newcommand{\wt}[1]{\widetilde{#1}}

\definecolor{myYellow}{RGB}{252,199,18} %
\definecolor{myBlue}{RGB}{51,102,204}
\definecolor{myRed}{RGB}{179,13,26}
\definecolor{myGreen}{RGB}{38,140,56}
\definecolor{myGray}{RGB}{130,128,133} %

\def\P{{\mathcal{P}}}
\def\K{{\mathcal{K}}}
\def\EE{{\mathcal{E}}}

\newcommand{\votingRule}{\ensuremath{\mathscr{R}}}

\def\numParties{t}
\def\numVoters{n}
\newcommand{\partySize}{\sigma}

\newcommand{\litcandPos}[2]{x_{#1}^{#2}}
\newcommand{\litcandNeg}[2]{\ol{x}_{{#1}}^{{#2}}}
\def\mytimes{{\raisebox{0.8pt}{$\scriptstyle \, \times$}}}
\def\score{\mathrm{score}}

\acmSubmissionID{1683}

\submissionType{Research Paper Track}

\title{Complexity of Nash-Stable Nominations in Elections with Parties}

\author{Katarína Cechlárová}
\affiliation{
  \institution{Pavol Jozef \v{S}af\'arik University}
  \city{Ko\v{s}ice}
  \country{Slovakia}}
\email{katarina.cechlarova@upjs.sk}
\orcid{0000-0002-9641-1351}

\author{Jörg Rothe}
\affiliation{
  \institution{HHU Düsseldorf}
  \department{MNF, Institut für Informatik}
  \city{Düsseldorf}
  \country{Germany}}
\email{rothe@hhu.de}
\orcid{0000-0002-0589-3616}

\author{\v{S}imon Schierreich}
\affiliation{
  \institution{AGH University of Krakow}
  \city{Krakow}
  \country{Poland}}
\affiliation{
  \institution{Czech Technical University in Prague}
  \city{Prague}
  \country{Czechia}}
\email{schiesim@fit.cvut.cz}
\orcid{0000-0001-8901-1942}

\author{Ildikó Schlotter}
\affiliation{
  \institution{ELTE Centre for Economic and Regional Studies}
  \city{Budapest}
  \country{Hungary}}
\affiliation{
  \institution{Budapest University of Technology and Economics}
  \city{Budapest}
  \country{Hungary}}
\email{schlotter.ildiko@krtk.elte.hu}
\orcid{0000-0002-0114-8280}

\author{Jana Woitaschik}
\affiliation{
  \institution{HHU Düsseldorf}
  \department{MNF, Institut für Informatik}
  \city{Düsseldorf}
  \country{Germany}}
\email{jana.woitaschik@hhu.de}
\orcid{0009-0006-0101-9493}

\begin{abstract}
    In a \emph{nomination game}, each party nominates one of its members for an upcoming election, and the party's utility depends on whether this nominee wins. We focus on the complexity of deciding whether such a game admits a Nash-stable nomination. Prior work considered only Plurality voting and assumed that a party is satisfied whenever its nominee is among the winners. We extend this model along two dimensions. First, we consider three utility models:
    \emph{optimistic}, the one studied in prior work; 
    \emph{pessimistic}, where a party is satisfied only if its nominee is the unique winner; and
    \emph{expected}, where co-winners share the utility equally. 
    Second, we go far beyond Plurality and study a broad range of voting rules, including Veto, Borda, Copeland$^\alpha$, Maximin, Schulze, and Approval Voting. For all of these rules except Approval Voting, we prove that Nash-stable nominations may fail to exist and that deciding their existence is \NPc. The problem remains hard even if every party has a constant size and, for many of these rules, even if the number of voters is constant. In contrast, for Approval Voting, a Nash-stable nomination always exists and can be found in polynomial time.
\end{abstract}


\renewcommand\footnotetextcopyrightpermission[1]{} %
\acmConference{}{}{}
\acmBooktitle{}

\begin{document}

\pagestyle{fancy}
\fancyhead{}
\fancyfoot[C]{\thepage}

\fancypagestyle{firstpagestyle}{
\fancyhf{} %
\fancyfoot[C]{\thepage} %
}

\allowdisplaybreaks

\maketitle 

\setlength{\footskip}{40pt}

\section{Introduction}
\label{sec:introduction}

The Commune Of Mostly Sincere voters and Overly Calculating parties (COMSOC) has to elect a new mayor for the upcoming term. Overall, six parties registered for the election: the Liquid Democrats, the Condorcet Coalition, the Independents and Irrelevant Alternatives, the Pareto Optimists, the Random Serial Dictators, and the D'Hondt Care Party. The commune's constitution requires each party to nominate exactly one of its members, after which all citizens vote on the nominees.
This rule keeps the ballot short and allows each party to put its entire campaign budget behind a single poster child. However, it also leaves every party with a question of considerable strategic importance: \emph{Who should be the nominee?}

For some parties, the answer is seemingly easy: every citizen prefers the Pareto Optimists' charismatic leader to any other member of the party, and the Random Serial Dictators simply draw a name from a hat.
For the rest, the answer hinges on the others. Whether the Liquid Democrats should nominate their firebrand or a more solid member depends on whom the Condorcet Coalition puts forward, and vice versa. Since the nominees can be replaced until the ballots go to print, every announcement may trigger a cascade of nominee switches among the other parties. This back-and-forth can only stabilize at nominations in which no party can gain by replacing its nominee while the others keep theirs. Such nominations are called \emph{Nash-stable} and are the focus of this paper.

\smallskip
Scenarios like this are not limited to our fictional commune. In politics, parties typically nominate a single candidate for a presidential election. Beyond politics, each country may submit only one film for the Academy Award for Best International Feature Film, only one song to the Eurovision Song Contest, and universities or departments are often allowed to nominate only one candidate for a prestigious award. The common theme is that the alternatives are partitioned into groups, each group can field only one of its members, and its chances depend on whom the others nominate. Following the literature, we refer to such groups as \emph{parties}.

The computational study of nominations in elections with parties was initiated by \citet{fal-gou-lan-les-mon:c:how-hard-is-it-for-a-party-to-nominate-an-election-winner}, who focused on the viewpoint of a single party~$P$ and introduced two problems.
In the \probName{Possible President} problem, the question is whether $P$ has a candidate who wins for \emph{some} nomination of the other parties, while in the \probName{Necessary President} problem, the question is whether $P$ has a candidate who wins for \emph{every} nomination of the other parties. The original paper studied both problems for Plurality voting. Subsequently, multiple works extended the study of these problems to further voting rules~\cite{cec-les-tre-han-han:j:hardness-of-candidate-nomination}, including Condorcet-consistent rules~\cite{sch-cec:c:candidate-nomination-for-condorcet-consistent-voting-rules}, positional scoring rules~\cite{sch-cec-tre:j:parameterized-complexity-of-candidate-nomination-for-elections-based-on-positional-scoring-rules}, and Schulze voting~\cite{rot-woi:c:possible-and-necessary-president-problem-in-schulze-voting,cec-rot-sch-sch:t:navigating-the-complexity-landscape-of-nominee-selection-in-schulze-voting}, analyzed the problems' parameterized complexity~\cite{mis:c:parameterized-party-nominations,sch-cec-tre:j:parameterized-complexity-of-candidate-nomination-for-elections-based-on-positional-scoring-rules}, and examined the \probName{Necessary President} problem in its own right~\cite{cec-sch:c:necessary-president}.
Both problems, however, treat the other parties as either \emph{fully cooperative} or \emph{fully adversarial}, whereas in practice, each of them pursues its own goals.

This limitation was later addressed in the work of \citet{fal-kaz-lis-sch-tur:c:computing-equilibrium-nominations}, who introduced \emph{nomination games} in which every party acts \emph{fully strategically}. In such a game, parties are players, their candidates are their actions, and each party's utility depends on whether its nominee wins the election. The natural question is then whether a Nash equilibrium in pure strategies exists, that is, a Nash-stable nomination as in our story. \citet{fal-kaz-lis-sch-tur:c:computing-equilibrium-nominations} explored this question for Plurality voting and a simple utility model, which we call \emph{optimistic}, in which a party receives utility~$1$ if its nominee is among the winners and~$0$ otherwise. We extend this initial study and explore the existence and complexity of Nash-stable nominations across three utility models and a broad range of voting rules.

A complementary perspective is offered by \citet{bor-lev-sha-str:j:primarily-about-primaries}, who study \emph{primaries}, in which each party's nominee is selected by a vote of party-affiliated voters. In contrast, the nominees in nomination games are strategically selected by the parties themselves.

\paragraph{Our Contributions.}

We broaden the study of \citet{fal-kaz-lis-sch-tur:c:computing-equilibrium-nominations} in two directions simultaneously: we introduce additional utility models and consider many more voting rules.
For the utility models, we revisit how parties value ties. The optimistic model lets each party assume that ties among winners are broken in its favor.
However, this may be a bit too optimistic, so we propose two alternatives.
With \emph{pessimistic utilities}, a party receives utility~$1$ if and only if its nominee is the \emph{only} winner~\cite{fal-rot:b:handbook-comsoc-control-and-bribery}.
\emph{Expected utilities} offer a middle ground: ties are broken uniformly at random, so a party whose nominee is one of $t$ co-winners receives utility~$1/t$~\cite{obr-elk-haz:c:ties-matter-voting-manipulation-revisited}.
As for voting rules, we go far beyond Plurality.
First, we stay within the family of positional scoring rules~\cite{you:j:social-choice-scoring-functions,zwi:b:handbook-comsoc-introduction-to-voting-theory} and consider $k$-Approval, \mbox{$k$-Veto}, and Borda.
Then, we turn to the Condorcet-consistent~\cite{con:b:condorcet-paradox,fis:j:condorcet} rules: Copeland$^\alpha$~\cite{cop:t:copeland}, Maximin~\cite{you:j:extending-condorcet}, and Schulze~\cite{sch:j:schulze-voting}.
Finally, we move away from the world of ordinal ballots and study Approval Voting~\cite{bra-fis:b:approval-voting}.
We analyze each of these rules under all three utility models through the lens of the computational problem \probName{$\votingRule$-Nash-Existence}: Given an election with parties, decide whether, for a fixed utility model, a Nash-stable nomination exists under~$\votingRule$.

Our results paint a mostly negative picture. For all considered rules except Approval Voting, the back-and-forth from our story may never stabilize: Nash-stable nominations may fail to exist, and \probName{$\votingRule$-Nash-Existence} is \NPc{} under all three utility models, except for Copeland$^0$ under pessimistic utilities, where its complexity remains open. Importantly, neither small parties nor a small electorate helps significantly, as most of our hardness results hold even if every party has constant size and, for Borda, Copeland$^\alpha$, Maximin, and Schulze, even if the number of voters is constant as well. The latter is particularly surprising, as few voters can make the closely related problem of candidate control tractable~\cite{che-fal-nie-tal:j:control-few-voters}. It also contrasts with the single-party perspective: \probName{Necessary President} is polynomial-time solvable for Borda, Maximin, and Copeland$^\alpha$ for every $\alpha \in [0,1]$~\cite{cec-sch:c:necessary-president}, and \probName{Possible President} is in \XP for various positional scoring rules when parameterized by the number of voters and the maximum party size~\cite{sch-cec-tre:j:parameterized-complexity-of-candidate-nomination-for-elections-based-on-positional-scoring-rules}. Still, with only two voters, the problem becomes polynomial-time solvable for Maximin and Schulze under optimistic and pessimistic utilities, while its complexity under expected utilities remains open.
Approval Voting, in stark contrast to all other considered rules, brings good news: at least one Nash-stable nomination always exists, and can be found in polynomial time, regardless of the utility model used.
An overview of our complexity results is provided in \Cref{tab:results}.

\begin{table}
    \caption{\label{tab:results}
      Overview of our results for $\boldsymbol{\votingRule}$-\probName{Nash-Existence}. Rows with a single result hold for all three utility models. Here, $\boldsymbol{\partySize}$ denotes the maximum party size and~$\boldsymbol{\numVoters}$ the number of voters; `exists' means that a Nash nomination is guaranteed.}
\centering
    \renewcommand{\arraystretch}{1.2}
      \begin{tabular}{@{\hspace{2pt}}lccc@{\hspace{2pt}}}
        \toprule
             Voting rule $\votingRule$ & Optimistic & Expected & Pessimistic
        \\\midrule
            $k$-Approval, $k$-Veto &
                \multicolumn{3}{c}{
                    \NPc for $\partySize$ constant%
                }
        \\\arrayrulecolor{rulegrey}\hline
            Borda &
                \multicolumn{3}{c}{
                    \NPc for $\partySize,\numVoters$ constant%
                }
        \\\hline
            Copeland$^\alpha$ &
                \multicolumn{3}{c}{
                    \NPc for $\partySize,\numVoters$ constant%
                }
        \\
            \hspace{1cm} for : &
                $\alpha \in [0,1]$ &
                $\alpha \in [0,1]$ &
                $\alpha \in (0,1]$
        \\\hline
            Schulze, Maximin   &
                \multicolumn{3}{c}{
                    \NPc for $\partySize,\numVoters$ constant
                }
        \\
            \hspace{1cm} for $\numVoters=2$ &
                in \Poly &
                ? &
                in \Poly
                \\[-3pt]
             &
                (exists) & (may not exist) & (exists)
        \\\hline
            Approval Voting  &
                \multicolumn{3}{c}{
                    in \Poly (always exists)
                }
        \\\arrayrulecolor{black}\bottomrule
        \end{tabular}
\end{table}

\section{Preliminaries}
\label{sec:prelim}
\appendixsection{sec:prelim}

We use $\mathbb{N}_+ = \{1,2,\ldots\}$ and let $[\ell] = \{1, \ldots , \ell\}$ for each~$\ell\in\mathbb{N}_+$.

\subsubsection*{Elections involving parties.}
An \emph{election with parties} is given as a triple $\EE = (C,V,\P)$, where $C$ is a set of candidates and $V$ a list of votes over~$C$, each represented either by a linear order over~$C$ or as an approval ballot.
In addition, $C$ is partitioned into a family $\P = \{P_1, \ldots, P_\numParties\}$ of \emph{parties}, i.e., %
$\bigcup_{i=1}^\numParties P_i = C$, and $P_i \cap P_j = \emptyset$ for $i \neq j$.
Each party $P_i$ nominates exactly one candidate~${p_i \in P_i}$ called its \emph{nominee}.
The set~$N$ containing the nominees of all parties in~$\P$ is a \emph{nomination}, formally defined as a candidate set satisfying $|P_i \cap N| = 1$ for each~$i \in [\numParties]$.
Consider the \emph{reduced election} $\EE(N) = (N,V)$ over~$N$ where we implicitly  restrict all votes in~$V$ to contain only the nominees from~$N$.
 For example, if there are two parties, $\P = \{P_1, P_2\} = \{\{a, c\}, \{b, d\}\}$, and $P_1$ nominates~$a$ whereas~$P_2$ nominates~$d$, then $\EE(N)$ is just an ordinary election (without parties) over $N = \{a, d\}$ as its candidate set, with the nominees representing their parties.
Let $\votingRule(N,V)$ denote the set of winners of $\EE(N)$ under some voting rule~$\votingRule$.

\subsubsection*{Nomination games.}
For any voting rule $\votingRule$ and any election with parties $(C,V,\P)$, define a \emph{nomination game} as a $|\P|$-player strategic game in normal form:
Each party is a player, so $\P = \{P_1, \ldots, P_\numParties\}$ is the set of players.
For each $i \in [\numParties]$, every candidate $c \in P_i$ corresponds to a possible strategy of~$P_i$.
A specific strategy profile is then induced by the parties' nominations.
We consider the following utility functions for a given strategy profile~$N = \{p_1,\ldots,p_\numParties\}$, where~$p_i$ is the nominee of~$P_i$ for each $i \in [\numParties]$:
\begin{enumerate}
          \item \emph{Optimistic utility functions}:%
\[
g_{i}(N) = \left\{
\begin{array}{ll}
  1 & \quad\text{if $p_i \in \votingRule(N,V)$;} \\
  0 & \quad\text{otherwise.}
\end{array}
\right.
\]

That is, $g_{i}(N) = 1$ if $P_i$'s nominee is among the winners of the reduced election, and $g_{i}(N) = 0$ otherwise.

            \item \emph{Expected utility functions}:
\[
g_{i}(N) = \left\{
\begin{array}{ll}
  \frac{1}{|\votingRule(N, V)|} & \quad\text{if $p_i \in \votingRule(N,V)$;} \\
  0       & \quad\text{otherwise.}
\end{array}
\right.
\]

That is, $g_{i}(N) = 1$ if $P_i$'s nominee is the unique winner of the reduced election; $g_{i}(N) = \nicefrac12$ if $P_i$'s nominee is one among two winners of the reduced election, and so on; and~${g_{i}(N) = 0}$ if $P_i$'s nominee does not win.

          \item \emph{Pessimistic utility functions}:
\[
g_{i}(N) = \left\{
\begin{array}{ll}
  1 & \quad\text{if $\votingRule(N,V) = \{p_i\}$;} \\
  0 & \quad\text{otherwise.}
\end{array}
\right.
\]

That is, $g_{i}(N) = 1$ if $P_i$'s nominee is the unique winner of the reduced election, and $g_{i}(N) = 0$ otherwise.
\end{enumerate}

Now we can apply the common game-theoretic concepts to nomination games.
Given a voting rule~$\votingRule$, a utility model, and
an election with parties $(C,V,\P)$, a nomination $N \subseteq C$ is said to be \emph{Nash-stable in~$(C,V,\P)$} (under~$\votingRule$ and the given utility model) if no party in~$\P$ has a \emph{Nash deviation}, that is, no party can increase its utility by unilaterally deviating from its nomination strategy in~$N$.

\begin{tcolorbox}[enhanced,breakable,colback=blue!4,colframe=blue!3,sharp corners,left=2pt,right=2pt,bottom=2pt,top=2pt]
\begin{example}
\label{exm:intro}
    Consider the following Plurality election~$\EE$ with two parties, $A=\{a_1,a_2\}$ and $B=\{b_1,b_2\}$, as well as four voters with the following preferences:
    \begin{align*}
        v_1 &\colon a_1 \, a_2 \, b_1 \, b_2; &  \quad
        v_3 &\colon a_1 \, b_1 \, b_2 \, a_2; \\
        v_2 &\colon a_2 \, b_2 \, a_1 \, b_1;  & \quad
        v_4 &\colon a_2 \, b_2 \, b_1 \, a_1;
    \end{align*}
    here (and elsewhere) we list candidates in some vote~$v$ in order of $v$'s preference (with the first one being $v$'s top choice).\\
    Consider the nomination~$N=\{a_1,b_1\}$; then the winner of the reduced election~$\EE(N)$ is~$a_1$. If party~$B$ changes its nominee to~$b_2$, then both parties obtain~$2$ points and become winners. Under optimistic or expected utilities, this is a Nash deviation for~$B$, and thus, $\{a_1,b_1\}$ is not Nash-stable. By contrast, under pessimistic utilities, nominating~$b_2$ will not raise $B$'s utility from~$0$, as $b_2$ is not a unique winner in~$\EE(\{a_1,b_2\})$.

    Assume that $B$ switches its nominee to~$b_2$. The resulting nomination~$N'=\{a_1,b_2\}$ is Nash-stable under optimistic utilities, because both parties are winners and thus obtain the maximum possible utility of~$1$. By contrast, $N'$ is not Nash-stable under expected utilities, because if~$A$ nominates~$a_2$, then it becomes the unique winner, raising its utility from~$\nicefrac{1}{2}$ to~$1$. The resulting nomination~$\{a_2,b_2\}$ is Nash-stable under all utility models.
\end{example}
\end{tcolorbox}

\Cref{exm:intro} demonstrates that finding a Nash-stable nomination under expected utilities can be more demanding than under pessimistic or optimistic ones; \Cref{obs:expected-implies-others} confirms this.

\begin{restatable}[\linkproof{obs:expected-implies-others}]{observation}{obsExpectedImpliesOthers}
    \label{obs:expected-implies-others}
    Nash stability under expected utilities implies Nash stability under optimistic and under pessimistic utilities.
\end{restatable}
\prooftoappendix{obs:expected-implies-others}{\obsExpectedImpliesOthers*}{
\begin{proof}
    Given a nomination~$N$ for  election~$\EE$, if some party~$P$ has a Nash deviation under pessimistic utilities, then this means that $P$'s nominee~$c$ is not the unique winner in~$\EE(N)$ but $P$ has a candidate~$c' \neq c$ such that $c'$ is the unique winner in~$\EE(N')$ for $N'=(N \setminus \{c\}) \cup \{c'\}$.
    In this case, switching its nominee to~$c'$ also increases the expected utility of~$P$, which is~$1$ for~$N'$ but is strictly less than~$1$ for~$N$, yielding a Nash deviation under expected utilities.

    Similarly, if $P$ has a Nash deviation under optimistic utilities, then~$P$'s nominee~$c$ is not a winner in~$\EE(N)$, but $P$ has a candidate~$c'$ that is a winner in~$\EE(N')$ for $N'=(N \setminus \{c\}) \cup \{c'\}$. Again, this implies a Nash deviation for~$P$ under expected utilities as well, since it raises its expected utility from~$0$ to some value strictly larger than~$0$.

    Thus, a Nash deviation under optimistic or pessimistic utilities is a Nash deviation under expected utilities too, proving the claim.
\end{proof}
}

\subsubsection*{Additional notation.}

For a set~$D \subseteq C$ of candidates, we fix an arbitrary linear order of its members and write $\ora{D}$ for the sequence listing the members of~$D$ in this order, and $\ola{D}$ for the sequence listing them in the reverse order; the same order is used in all votes. For example, if~$D = \{b, c\}$ and $\ora{D} = b\ c$, then $v\colon d\ \ora{D}\ a$ denotes the vote~$v\colon d\ b\ c\ a$, whereas $v\colon d\ \ola{D}\ a$ denotes~$v\colon d\ c\ b\ a$.

\subsubsection*{The Computational Problem.}
\toappendix{
    Let us briefly consider the verification problem for Nash stability, defining it for any given voting rule~$\votingRule$ and utility model as follows:

    \EP{$\votingRule$-Nash-Verification}
       {An election with parties $\EE$, a nomination $N$ for~$\EE$.}
       {Is $N$ Nash-stable in~$\EE$ under~$\votingRule$ and the considered utility model?}

First, we observe that Nash verification is easy to solve.

\begin{proposition}
  \label{prop:Nash-verification}
  For each voting rule $\votingRule$ that allows to determine winners in polynomial time, $\votingRule\textsc{-Nash-Verification}$ is in \Poly for optimistic, expected, and pessimistic utility functions.
\end{proposition}
\begin{proof}%
  Given an election with parties $(C, V, \P)$ and a nomination $N \subseteq C$, our algorithm checks for each party whether nominating a candidate not in $N$ can increase its utility, provided all other parties remain loyal to their nominee in~$N$.
  If there is such a candidate, $N$ is not Nash-stable; otherwise, it is Nash-stable.
  In total, the polynomial-time algorithm for determining $\votingRule$ winners needs to be invoked at most $|C|-|\P|$ times.
\end{proof}
}

We study nomination games through the lens of the following computational problem, which we define for each voting rule~$\votingRule$ and each of the three utility models.

    \EP{$\votingRule$-Nash-Existence}
       {An election with parties $\EE$.}
       {Is there a nomination for~$\EE$ that is Nash-stable under~$\votingRule$ and the considered utility model?}

First, we observe that for all polynomial-time computable rules, \probName{\votingRule-Nash-Existence} is in \NP. Importantly, this is true for all voting rules we consider in this work.

\begin{restatable}[\linkproof{prop:Nash-existence}]{proposition}{propNashexistence}
  \label{prop:Nash-existence}
  For each voting rule $\votingRule$ that allows to determine winners in polynomial time, $\votingRule\textsc{-Nash-Existence}$ is in \NP for optimistic, expected, and pessimistic utility functions.
\end{restatable}

\prooftoappendix{prop:Nash-existence}{\propNashexistence*}{
\begin{proof}
  Solutions for $\votingRule$-\textsc{Nash-Existence} have the form of a nomination~$N$, which can be nondeterministically guessed.
  Whether or not a solution is valid (i.e., Nash-stable) can be verified by the algorithm from \Cref{prop:Nash-verification} that runs in polynomial time for voting rules whose winners can be determined in~\Poly.
\end{proof}
}

Note that if winners under~$\votingRule$ can be determined in polynomial time, then so can a \emph{best response} of a party~$P_i$ to a nomination~$N$, that is, a candidate $c \in P_i$ maximizing $g_i((N \setminus P_i) \cup \{c\})$: it suffices to compute the winners of the $|P_i|$ reduced elections obtained by letting $P_i$ nominate each of its members in turn.
A nomination is Nash-stable if and only if each nominee in it is a best response of its party.
Hence, the hardness of \probName{$\votingRule$-Nash-Existence} established below does not stem from the individual decisions of the parties, but from their interaction.

\subsubsection*{The \BalancedSat{} problem.}
In our \NPhness proofs, we will use (polynomial-time many-one) reductions from the problem
\BalancedSat, which was shown to be \NPc by Berman \emph{et al.}~\cite{ber-kar-sco:tr:balanced-sat}.
An instance of
\BalancedSat is a Boolean formula $\varPhi$ with clauses $K_1,\dots,K_{m_\varPhi}$ and variables $x_1,\dots, x_{n_\varPhi}$ such that each clause contains exactly three literals and each variable occurs in $\varPhi$ exactly twice nonnegated and exactly twice negated.
For $j \in [n_\varPhi]$, we will denote the two occurrences of $x_j$ and of $\ol{x}_j$ as $x_j^1, x_j^2$ and as $\ol{x}_j^1, \ol{x}_j^2$, respectively.
For $i \in [m_\varPhi]$, let $L_i = \left\{\ell^1_i,\ell^2_i,\ell^3_i\right\}$ denote the set of three literal occurrences appearing in clause~$K_i$; note that each $\ell_i^k$ in $L_i$ belongs to the set $\bigl\{x_j^1,x_j^2,\ol{x}_j^1,\ol{x}_j^2\bigr\}$ for some $j\in [n_\varPhi]$.
Without loss of generality, we assume that no clause contains a literal as well as its negation.

\section{Positional Scoring Rules}
\label{sec:scoringRules}
\appendixsection{sec:scoringRules}

We start with a variety of voting rules from the broad family of positional scoring rules.

Plurality voting is perhaps the simplest voting rule and belongs to the family of positional scoring rules where, given a scoring vector $\lambda = (\lambda_1, \ldots , \lambda_m)$ such that $\lambda_1 \geq \lambda_2 \geq \cdots \geq \lambda_m$ for an election $(C, V)$ with $m$ candidates, each candidate in position $i$ of a vote scores~$\lambda_i$ points.
Whoever scores the most points from all votes in $V$ wins;
note that there can be more than one winner.
For some $k \leq m$, scoring vectors $(\underbrace{1,\ldots,1}_{k},\underbrace{0,\ldots,0}_{m-k})$ and $(\underbrace{1,\ldots,1}_{m-k},\underbrace{0,\ldots,0}_{k})$ define \emph{$k$-Approval} and \emph{$k$-Veto}  rules, respectively; in particular, $1$-Approval is \emph{Plurality} and $1$-Veto is \emph{Veto}.
\emph{Borda} for~$m$ candidates is the rule with scoring vector $(m-1, m-2, \ldots , 0)$; i.e., a candidate in the $i$-th position of a vote scores $m-i$ points from it.

\subsubsection*{Plurality.}

First, we show that under all considered utility functions, deciding Plurality-\probName{Nash-Existence} is \NPc.
Note that the hardness for optimistic utilities follows from the result of Faliszewski \emph{et al.}~\cite{fal-kaz-lis-sch-tur:c:computing-equilibrium-nominations}, which shows that the problem is \NPc already for single-peaked preferences.
In contrast to this, we show that the problem is intractable even if each party is of constant size.

  \begin{theorem}
  \label{thm:Plurality-nash}
    For pessimistic, expected, and optimistic utility functions, Plurality-\probName{Nash-Existence} is \NPc, even if each party has at most three members.
\end{theorem}

\begin{proof}
  Membership in~\NP follows from \Cref{prop:Nash-existence}; we prove \NPhness by a reduction from
  \BalancedSat.

    \smallskip
    \proofsubparagraph{\textbf{Construction.}}
    Let
    $\varPhi$ be an input formula with %
    variables $x_1, \ldots, x_{n_\varPhi}$ and %
    clauses $K_1, \ldots, K_{m_\varPhi}$.
    Without loss of generality, we assume that $n_\varPhi \geq 2$.
    We construct an instance of Plurality-\probName{Nash-Existence}.

    \proofsubparagraph{Candidates.}
    The election has $m = 5 + 6 n_\varPhi$ candidates:
    \begin{itemize}
        \item There are five \emph{special candidates}: $a_1$, $a_2$, $b_1$, $b_2$, and~$p$.
        \item For each variable $x_i$, there are four \emph{occurrence candidates}, namely two positive ones, $\litcandPos{i}{1}$ and~$\litcandPos{i}{2}$, and
        two negative ones, $\litcandNeg{i}{1}$ and~$\litcandNeg{i}{2}$, and two \emph{guard candidates}, a positive guard~$g^+_i$ and a negative guard~$g^-_i$.
    \end{itemize}

    \noindent\emph{Parties.}
    There are $3 + n_\varPhi + m_\varPhi$ parties, each of size at most three:
    \begin{itemize}
        \item The \emph{critical parties}: $A = \{a_1, a_2\}$, $B = \{b_1, b_2\}$, and $P = \{p\}$.
        \item $n_\varPhi$ \emph{variable parties}: $P_{x_i} = \{g^+_i, g^-_i\}$ for $i \in [n_\varPhi]$.
        \item $m_\varPhi$ \emph{clause parties}: For each $j \in [m_\varPhi]$, party $P_{K_j}$ consists of
        the three occurrence candidates corresponding to the literal occurrences in~$L_j$. As every literal occurrence belongs to exactly one clause, each occurrence candidate belongs to exactly one clause party.
    \end{itemize}

    \noindent\emph{Voters.}
    We describe each vote by listing candidates at top positions; unlisted candidates fill the remaining positions in an arbitrary but fixed order, identically across votes.
    The votes, displayed with their multiplicities, are as follows:
    \allowdisplaybreaks
    \begin{align*}
        1 \mytimes & && v_1 \colon a_2\,b_2\,a_1\,b_1\,\cdots; \\
        1 \mytimes & && v_2 \colon a_1\,b_1\,a_2\,b_2\,\cdots; \\
        1 \mytimes & && v_3 \colon b_1\,b_2\,a_1\,a_2\,\cdots; \\
        (n_\varPhi^3 - n_\varPhi^2) \mytimes & && v_4 \colon a_1\,a_2\,\cdots; \\
        (n_\varPhi^3 - n_\varPhi^2) \mytimes & && v_5 \colon b_1\,b_2\,\cdots; \\
        \text{for each } i \in [n_\varPhi], n_\varPhi^2 \mytimes & && v_i^+ \colon \litcandPos{i}{1}\,\litcandPos{i}{2}\,g^+_i\,p\,\cdots; \\
        \text{for each } i \in [n_\varPhi], n_\varPhi^2 \mytimes & && v_i^- \colon \litcandNeg{i}{1}\,\litcandNeg{i}{2}\,g^-_i\,p\,\cdots.
    \end{align*}
    Votes $v_1$, $v_2$, and~$v_3$ are the \emph{cyclic votes}, the copies of $v_4$ and $v_5$ are the \emph{certain votes} (for $A$ and~$B$, respectively), and the copies of~$v_i^+$ and~$v_i^-$ the \emph{positive} and \emph{negative variable votes} for~$x_i$.
    The total number of voters is
    $
        n = 3 + 2(n_\varPhi^3 - n_\varPhi^2) + 2 n_\varPhi \cdot n_\varPhi^2 = 4 n_\varPhi^3 - 2 n_\varPhi^2 + 3.
    $

    \smallskip
    \noindent\emph{Notation.}
    Under Plurality, a nominee scores~$1$ in a vote exactly if it occupies the first \emph{restricted position}, i.e., it is the earliest-ranked nominee in the full vote.
    For some nomination~$N$, let $\score_N(c)$ denote the score of~$c$ in~$\EE(N)$.
    Fix a nomination~$N$, and let the nominees of the parties~$A$, $B$, $P_{x_i}$, and $P_{K_j}$ be denoted by~$\hat a$, $\hat b$, $\hat g_i$, and $\hat \ell_j$, respectively.

    \smallskip
    \noindent\emph{Cyclic-vote scores.} As no candidate outside $\{a_1, a_2, b_1, b_2\}$ appears at a top position of any cyclic vote, no other candidate scores from these votes, and the scores of nominees from $\{a_1, a_2, b_1, b_2\}$ depending on the  identities of the nominees are:
    \[
    \begin{array}{cccccc}%
      \toprule
            \text{Case }(\hat a, \hat b) & v_1\text{ top} & v_2\text{ top} & v_3\text{ top} & \text{score of }\hat a & \text{score of } \hat b \\
            \midrule
            (a_1, b_1) & a_1 & a_1 & b_1 & 2 & 1 \\
            (a_1, b_2) & b_2 & a_1 & b_2 & 1 & 2 \\
            (a_2, b_2) & a_2 & a_2 & b_2 & 2 & 1 \\
            (a_2, b_1) & a_2 & b_1 & b_1 & 1 & 2 \\
      \bottomrule
    \end{array}
    \]

    \smallskip
    \noindent\emph{Certain-vote scores.}
    The only nominee that scores from every copy of~$v_4$ is $\hat a$, and symmetrically, the only nominee scoring from all copies of~$v_5$ is $\hat b$.  Hence, $\hat a$ accrues $n_\varPhi^3 - n_\varPhi^2$ %
    and $\hat b$ accrues $n_\varPhi^3 - n_\varPhi^2$ %
    from these votes.
     In every case, exactly one of $\hat a$ and $\hat b$ scores $n_\varPhi^3 - n_\varPhi^2 + 2$---the \emph{cyclic winner}---and the other scores $n_\varPhi^3 - n_\varPhi^2 + 1$.
     Notice that the occurrence candidates $\litcandPos{i}{1},\litcandPos{i}{2}$ and the guard candidate~$g_i^+$ can score only from the $n_\varPhi^2$ copies of $v_i^+$;
     similarly, $\litcandNeg{i}{1},\litcandNeg{i}{2}$ and the guard candidate $g_i^-$ can score only from the $n_\varPhi^2$ copies of $v_i^-$. Since  $n_\varPhi \geq 2$ implies $n_\varPhi^3+1 > 2n_\varPhi^2$, which is equivalent to $n_\varPhi^3 - n_\varPhi^2 + 1 > n_\varPhi^2$, we obtain that only~$p$, $\hat a$, and~$\hat b$ may become winners. Note however, that $\score_N(p)$ is always divisible by~$n_{\varPhi}^2$, whereas the score of~$\hat a$ and of~$\hat b$ is not. Since $\score_N(\hat a) \neq \score_N(\hat b)$, we have the following.

     \begin{claim}\label{claim:abxy}
        $\votingRule(N,V)=\{p\}$ or $\,\votingRule(N,V)\in \{\{\hat a\},\{\hat b\}\}$. %
    \end{claim}

    \smallskip
    \noindent\emph{Variable-vote scores.}
    In each copy of $v_i^+$, the first restricted position is the earliest-ranked nominee among~$\litcandPos{i}{1}$, $\litcandPos{i}{2}$, $g^+_i$, and~$p$.
    Hence, $p$ takes the top of $v_i^+$ if and only if none of $\litcandPos{i}{1}$, $\litcandPos{i}{2}$, or~$g^+_i$ is nominated.
    Similar observations hold for $v_i^-$. Therefore, for each $i$, define
    $t^+_{N,i} = 1$ if~$\{\litcandPos{i}{1}, \litcandPos{i}{2}, g^+_i\} \cap N=\emptyset$ and $t^+_{N,i} = 0$ otherwise; analogously, $t^-_{N,i} = 1$ if~$\{\litcandNeg{i}{1}, \litcandNeg{i}{2}, g^-_i\} \cap N=\emptyset$ and $t^-_{N,i} = 0$ otherwise.
Hence,
    \begin{equation*}
        \score_N(p) = n_\varPhi^2 \sum_{i=1}^{n_\varPhi} \left(t^+_{N,i}+t^-_{N,i}\right).
    \end{equation*}

Notice also that $t_{N,i}^+=t_{N,i}^-=1$ is not possible due to the party structure, implying $\score_N(p)\leq n_\varPhi^3$. Moreover, if $\score_N(p)\ne n_\varPhi^3$, then $\score_N(p)\le n_\varPhi^3-n_\varPhi^2$.

    \proofsubparagraph{\textbf{Correctness of the construction.}}
    Suppose that $\varPhi$ admits a satisfying assignment~$\tau^*$. Define nomination~$N^*$ by:
    \begin{itemize}
        \item $\hat a = a_1$ and $\hat b = b_1$.
        \item $\hat g_i = g^+_i$ if $\tau^*(x_i) = 1$, else $\hat g_i = g^-_i$.
        \item For each clause party~$P_{K_j}$, $\hat\ell_j$ is some member of $P_{K_j}$ whose corresponding occurrence is true under~$\tau^*$ (which exists, since $\tau^*$ satisfies~$K_j$).
    \end{itemize}
As  a satisfying assignment is consistent, $t^+_{N^*,i} = t^-_{N^*,i}$ is impossible for any $i\in [n_\varPhi]$. Therefore, $\score_{N^*}(p)=n_\varPhi^3$ and, thus, $p$ is the only winner of the reduced election.

To see that $N^*$ is Nash-stable, let us realize the following. Assume that a critical party $A$ or $B$ changes its nomination. This may possibly increase its score from $n_\varPhi^3-n_\varPhi^2+1$ to  $n_\varPhi^3-n_\varPhi^2+2$, but since  $\score_{N^*}(p)$ remains unchanged, this will not move up the new nominee to the set of winners and so the utility of the deviating party will not increase. We have already shown that no variable or clause party can secure winning in a reduced election, so these parties do not have a Nash deviation. Thus, $N^*$ is Nash-stable.

In the reverse direction, suppose that $N$ is Nash-stable (under any one of the three utility models).
    We show that $\varPhi$ is satisfiable. Because of Claim~\ref{claim:abxy}, it suffices to distinguish two cases.

    \begin{itemize}
        \item $\votingRule(N,V)=\{p\}$. This is only possible if for each $i\in [n_\varPhi]$ exactly one of $t_{N,i}^+$ and  $t_{N,i}^-$ is equal 1 and the other is 0. Define the truth valuation $\tau$ for $\varPhi$ as follows: $\tau(x_i)=0$ if $t_{N,i}^+=1$ and  $\tau(x_i)=1$ otherwise.
        The definition of values $t_{N,i}^+$ and  $t_{N,i}^-$ implies that the nominations of clause parties are consistent, i.e.,  every nominated occurrence candidate corresponds to a true literal according to $\tau$. Since each party must nominate a candidate, this implies that $\tau$ satisfies $\varPhi$.
        \item $\votingRule(N,V)\in \{\{\hat a\},\{\hat b\}\}$. In this case the scores of all nominees outside $\{a_1,a_2,b_1,b_2\}$ are smaller than $n_\varPhi^3-n_\varPhi^2+1$, which is the smaller of the scores of nominees from $\{a_1,a_2,b_1,b_2\}$. Figure~\ref{fig:Plurality-cycle} depicts the four possible  nominations by parties~$A$ and $B$, showing that none of them can be Nash-stable.
\end{itemize}

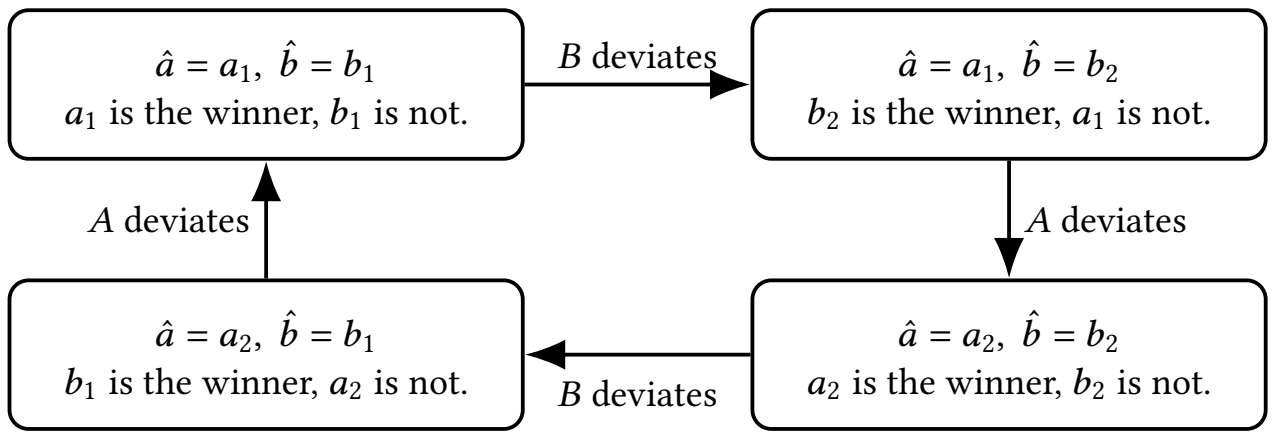
\begin{figure}
      \centering
  \resizebox{\columnwidth}{!}{
  \begin{tikzpicture}[
    box/.style={
        rectangle, rounded corners, draw=black, thick,
        minimum width=3.8cm, minimum height=1.1cm,
        align=center, font=\small
    },
    arr/.style={
        -{Latex[length=3mm]}, thick
    },
    every node/.style={font=\small}
]

\node[box] (B1) at (0,2)  {$\hat a=a_1,\ \hat b=b_1$ \\ $a_1$ is the winner, $b_1$ is not.};
\node[box] (B2) at (5.5,2)  {$\hat a=a_1,\ \hat b=b_2$ \\ $b_2$ is the winner, $a_1$ is not.};
\node[box] (B3) at (5.5,0)  {$\hat a=a_2,\ \hat b=b_2$ \\ $a_2$ is the winner, $b_2$ is not.};
\node[box] (B4) at (0,0)  {$\hat a=a_2,\ \hat b=b_1$ \\ $b_1$ is the winner, $a_2$ is not.};

\draw[arr] (B1) -- (B2) node[midway, above] {$B$ deviates};
\draw[arr] (B2) -- (B3) node[midway, right] {$A$ deviates};
\draw[arr] (B3) -- (B4) node[midway, below,yshift=-2pt] {$B$ deviates};
\draw[arr] (B4) -- (B1) node[midway, left]  {$A$ deviates};

\end{tikzpicture}
}
  \caption{%
    Nash deviations  for parties~$\boldsymbol{A}$ and~$\boldsymbol{B}$ in the proof of \Cref{thm:Plurality-nash}.}
\label{fig:Plurality-cycle}
\end{figure}

Thus, a Nash-stable nomination $N$ satisfies $\votingRule(N,V)=\{p\}$, and leads to a satisfying truth assignment  for~$\varPhi$, finishing the proof.
    \end{proof}

The reduction can be easily adapted to $k$-Approval  for any constant $k\in \mathbb{N}$.
The main idea is to add $k-1$ vote-specific singleton dummy parties whose candidates are at the $k-1$ top positions in $v$ and on some bottom position for any other vote.

\begin{corollary}\label{cor:k-Approval}
For pessimistic, expected, and optimistic utility functions, $k$-Approval-\probName{Nash-Existence} is \NPc for any constant $k$, even if each party is of size at most three.
  \end{corollary}

\subsubsection*{Veto.}

Next, we consider Veto elections.
Note that \Cref{thm:Veto-nash} does not follow from \Cref{cor:k-Approval}: in a reduced election with $\numParties$ nominees, Veto coincides with $(\numParties-1)$-Approval, and the number~$\numParties$ of parties is part of the input and thus unbounded, whereas \Cref{cor:k-Approval} requires $k$ to be a fixed constant.
Our reduction for Veto-\probName{Nash-Existence} uses similar ideas to the ones presented for Plurality.

\begin{restatable}[\linkproof{thm:Veto-nash}]{theorem}{thmVetonash}
\label{thm:Veto-nash}
    For pessimistic, expected, and optimistic utility functions, Veto-\probName{Nash-Existence} is \NPc, even if each party is of size at most two.
\end{restatable}
\prooftoappendix{thm:Veto-nash}{\thmVetonash*}{
\begin{proof}
  Membership in~\NP follows from \Cref{prop:Nash-existence}, so it suffices to prove \NPhness.
  We again reduce from \BalancedSat{}.

    \smallskip
    \proofsubparagraph{\textbf{Construction.}}
    Let~$\varPhi$ be an instance of \BalancedSat{} containing $n_\varPhi$ variables $x_1, \ldots, x_{n_\varPhi}$ and $m_\varPhi$ clauses $K_1, \ldots, K_{m_\varPhi}$.
    From $\varPhi$, we construct an election with parties.

    \proofsubparagraph{Candidates and parties.}
    The constructed election has five \emph{special candidates}, $a_1$, $a_2$, $b_1$, $b_2$, and $p$, and two \emph{literal candidates}, $x_i$ and~$\ol{x}_i$, for each~$i \in [n_\varPhi]$.
    Hence, we have $m = 5 + 2 n_\varPhi$ candidates.
    The candidates are partitioned into parties as follows: There are three \emph{critical parties}, $A = \{a_1, a_2\}$, $B = \{b_1, b_2\}$, and $P^* = \{p\}$, and $n_\varPhi$ \emph{variable parties} $P_{x_i} = \{x_i, \ol{x}_i\}$.
    Overall, we have $3 + n_\varPhi$ parties, and each of them is of size at most two.
    Given some nomination, we shall denote by $\hat a, \hat b$, and $\hat x_i$ the nominees of parties~$A$, $B$, and~$P_{x_i}$, respectively.

    \proofsubparagraph{Voters.}
    For brevity, we describe each vote by listing the candidates at its bottom positions; all unlisted candidates fill the higher positions in an arbitrary order.
    The votes, with multiplicities, are as follows.
    \begin{align*}
        1 \mytimes                 && & v_1 \colon \cdots\, a_1\,b_1\,a_2\,b_2; \\
        1 \mytimes                 && & v_2 \colon \cdots\, a_2\,b_2\,a_1\,b_1; \\
        1 \mytimes                 && & v_3 \colon \cdots\, b_1\,b_2\,a_1\,a_2; \\
        \text{for each}~j \in [m_\varPhi], 2 \mytimes && & v_{K_j}^{(1)} \colon \cdots\, p\,\ell_{j}^{3}\,\ell_{j}^{2}\,\ell_{j}^{1}; \\
        \text{for each}~j \in [m_\varPhi], 2 \mytimes && & v_{K_j}^{(2)} \colon \cdots\, p\,\ell_{j}^{1}\,\ell_{j}^{3}\,\ell_{j}^{2}; \\
        \text{for each}~j \in [m_\varPhi], 2 \mytimes && & v_{K_j}^{(3)} \colon \cdots\, p\,\ell_{j}^{2}\,\ell_{j}^{1}\,\ell_{j}^{3}
    \end{align*}
    where $\ell_j^1,\ell_j^2,\ell_j^3$ denote the three literal candidates corresponding to the literals appearing in~$K_j$, in some arbitrarily fixed order.\footnote{Note that here we abuse the notation: according to our notation for \BalancedSat, $\{\ell_j^1,\ell_j^2,\ell_j^3\}$ denotes the set of literal occurrences in~$K_j$; here, however, we simply use it as the set of literals in~$K_j$.}
    Votes $v_1$, $v_2$, and $v_3$ are called the \emph{cyclic votes}, and the copies of~$v_{K_j}^{(1)}, v_{K_j}^{(2)}, v_{K_j}^{(3)}$ are the \emph{clause votes} corresponding to clause~$K_j$.  The total number of voters is $n = 3 + 6 m_\varPhi$.

    By construction, each literal candidate $\ell_{j}^{r}$ is the last entry in $v_{K_j}^{(r)}$; combined with the assumption that every variable of~$\varPhi$ appears in exactly two clauses negated and in exactly two  clauses nonnegated,  this guarantees that every literal candidate sits at the last position of exactly four clause votes and in no other vote. Therefore, the score of any nominated literal candidate is at most $n-4$.

    In all cyclic votes, the last position  is always occupied by some candidate $c\in\{a_1,a_2,b_1,b_2\}$  and the score of these candidates is in each nomination either $n-1$ or $n-2$, according to the table below.

    \[
        \begin{array}{cccccc}
            \toprule
            \multirow{2}{*}{Case $(\hat a, \hat b)$} & \multicolumn{3}{c}{\text{ last candidate}} & \multicolumn{2}{c}{ \# \text{ cyclic votes}} \\
            & \text{in }v_1 & \text{in }v_2 & \text{in }v_3
            & \text{with $\hat a$ last} & \text{with $\hat b$ last}\\
            \midrule
            (a_1, b_1) & b_1 & b_1 & a_1 & 1 & 2 \\
            (a_1, b_2) & b_2 & a_1 & a_1 & 2 & 1 \\
            (a_2, b_2) & b_2 & b_2 & a_2 & 1 & 2 \\
            (a_2, b_1) & a_2 & b_1 & a_2 & 2 & 1 \\
            \bottomrule
        \end{array}
    \]

Now assume that $\varPhi$ is satisfied by some truth assignment $\tau^*$.
    Consider the nomination~$N^*$ defined by
    \[
        \hat x_i = \begin{cases} x_i & \text{if } \tau^*(x_i) = 1, \\ \ol{x}_i & \text{otherwise}, \end{cases}
        \qquad \hat a = a_1, \qquad \hat b = b_1.
    \]
As   $\varPhi$ is satisfied by  $\tau^*$, each clause contains at least one true literal, and so there is no clause vote in which candidate $p$ is the least-preferred nominee. Therefore $\score_{N^*}(p)=n$ and $\votingRule(N^*,V)=\{p\}$.
Under either utility model, $P^*$ obtains utility~$1$ while every other party has utility~$0$ under~$N^*$.

It is easy to see that $N^*$ is Nash-stable, as no deviation by party~$A$ or~$B$ can increase its score above $n-1$. Variable parties always receive a score at most~$n-4$ and, thus, have no Nash deviations, showing that $N^*$ is Nash-stable.

Conversely, assume that $N$ is Nash-stable under any one of the three utility models.
    We show that $\varPhi$ is satisfiable. Note that since $p$ receives an even score under every nomination, $p$ can only be a winner in the reduced election if its score is~$n$ (since either~$\hat a$ or~$\hat b$ has score~$n-1$).  Thus,
    it suffices to distinguish two cases.

    \begin{itemize}
        \item $\votingRule(N,V)=\{p\}$. This is only possible if $p$ is not the last nominee in any clause vote. We therefore define each variable  $x_i$ to be true if $P_{x_i}$ nominates $x_i$ and to be false otherwise. It is easy to see that this truth assignment satisfies~$\varPhi$.
        \item $\votingRule(N,V)\in \{\{\hat a\},\{\hat b\}\}$. Such a nomination is not Nash-stable, and the profitable deviations are exactly the same as illustrated in Figure~\ref{fig:Plurality-cycle}.
\end{itemize}
Therefore, a Nash-stable nomination $N$ satisfies $\votingRule(N,V)=\{p\}$, and leads to a satisfying truth assignment for~$\varPhi$.
\end{proof}
}

Again, generalizing the result for $k$-Veto elections using dummy candidates is straightforward.

\begin{restatable}[\linkproof{cor:veto}]{corollary}{corveto}
\label{cor:veto}
For pessimistic, expected, and optimistic utility functions, $k$-Veto-\probName{Nash-Existence} is \NPc for any constant~$k$, even if each party is of size at most two.
\end{restatable}

\prooftoappendix{cor:veto}{\corveto*}{
\begin{proof}
    It is easy to see that by adding $k-1$ dummy singleton parties   for each vote $v$ and placing their candidates at the bottom of every voter in the construction proving \Cref{thm:Veto-nash}, we can extend the previous reduction to work for $k$-Veto.
\end{proof}
}

\subsubsection*{Borda.}
Recall now the \emph{Borda voting rule} where, in an election over~$t$ candidates, each voter~$v$ assigns $t-1$ points to its top choice, $t-2$ points to its second choice, and so on, with the least-preferred candidate obtaining zero score from~$v$.
In other words, $v$ assigns some score~$s$ to a given candidate~$c$ exactly if $s$ is the number of candidates ranked lower than~$c$ by~$v$.
The \emph{Borda score of candidate~$c$} is the total number of points obtained by~$c$ from all voters.

\begin{restatable}[\linkproof{thm:borda-nash}]{theorem}{thmbordanash}
\label{thm:borda-nash}
    Borda-\probName{Nash-Existence} is \NPc
    \begin{itemize}
    \item[(a)] under expected and optimistic utility functions, even if each party has at most two members;
    \item[(b)] under pessimistic utility functions, even if all but one party has two members, and one party has three members.
    \end{itemize}
    Moreover, the results hold even if the number of voters is constant.
\end{restatable}
\begin{proofsketch}
  We sketch a reduction from \BalancedSat that proves statement~(a).
  Let $\varPhi$ be an input formula with $n_\varPhi$ variables~$x_1, \ldots, x_{n_\varPhi}$ and $m_\varPhi$ clauses $K_1, \ldots, K_{m_\varPhi}$.
  We construct an instance of Borda-\probName{Nash-Existence}.

  \smallskip
  \proofsubparagraph{\textbf{Construction.}}
  For each variable~$x_i$, we create a \emph{variable party} $P_i=\{x_i, \ol{x}_i\}$, containing two
  \emph{literal candidates} corresponding to~$x_i$.
  For each clause~$K_j$, we create \emph{clause parties} $A_j=\{a_j^1,a_j^2\}$ and~$B_j=\{b_j^1,b_j^2\}$.
  Moreover, we additionally create two \emph{special candidates}, $p$ and~$q$, both forming a singleton party.
  Let $L$ denote the set of candidates in variable parties (i.e., the set of all
  literal candidates), and $R$ the set of the remaining candidates; we let $C=L \cup R$.
  Furthermore, for each
  $j \in [m_\varPhi]$, we let $C_j$ denote the set of all literal candidates corresponding to the literals
  contained in clause~$K_j$; note that $C_j$ is a set of three candidates in the constructed election
  $\EE = (C,V,\P)$ who do not form a party.

  To define~$V$, we create three \emph{clause voters},~$v_j^1$, $v_j^2$, and~$v_j^3$, for each clause~$K_j$; a \emph{guard voter}~$w$; and three additional  \emph{special voters},~$u^1$, $u^2$, and~$u^3$.
  We further create a \emph{twin} for each of these voters, denoting by~$\hat v$ the twin of voter~$v$.
  The preferences of clause voters are:
  \allowdisplaybreaks
  \begin{equation}
  \notag
  \begin{split}
    v_j^1 &\colon \ora{C_j}\,\, a_j^1\, b_j^1\, a_j^2\, b_j^2\, \,\ora{C \setminus (A_j \cup B_j \cup C_j)};
    \\
    \hat{v}_j^1 &\colon
    \ola{C \setminus (A_j \cup B_j \cup C_j)} \,\, \ola{C_j}\,\, a_j^1\, b_j^1\, a_j^2\, b_j^2;
    \\
    v_j^2 &\colon \ora{C_j}\,\, b_j^2\, a_j^1\, a_j^2\, b_j^1\, \,\ora{C \setminus (A_j \cup B_j \cup C_j)};
    \\
    \hat{v}_j^2 &\colon \ola{C \setminus (A_j \cup B_j \cup C_j)} \,\, \ola{C_j}\,\, b_j^2\, a_j^1\, a_j^2\, b_j^1;
    \\
    v_j^3 &\colon \ora{C_j}\,\, b_j^1\, a_j^2\, b_j^2\, a_j^1\, \,\ora{C \setminus (A_j \cup B_j \cup C_j)};
    \\
    \hat{v}_j^3 &\colon \ola{C \setminus (A_j \cup B_j \cup C_j)} \,\, \ola{C_j}\,\, b_j^1\, a_j^2\, b_j^2\, a_j^1.
    \end{split}
    \end{equation}
    The preferences of the special and guard voters and their twins are:
    \begin{align*}
    u^1, u^2 &\colon p\, q \, \, \ora{C \setminus \{p,q\}};
    \qquad&
    u^3 &\colon q\, p \, \,\ora{C \setminus \{p,q\}};
    & \qquad w &\colon \ora{R} \,\, \ora{L};
    \\
    \hat{u}^1, \hat{u}^2 &\colon
    \ola{C \setminus \{p,q\}}\, \, p\, q ;
    \qquad&
    \hat{u}^3 &\colon \ola{C \setminus \{p,q\}}\, \, q\, p;
    & \qquad
    \hat{w} &\colon \ola{R} \,\, \ola{L}.
  \end{align*}

  Let us compute the Borda score of each possible nominee in some reduced election
  $\EE(N)$.
  There are $t=n_\varPhi+2m_\varPhi+2$ parties in total;
  set~$R$ is the disjoint union of exactly $2m_\varPhi+2$ parties while $L$ is the disjoint union of exactly $n_\varPhi$ parties.
  \begin{description}%
      \item[Contribution of clause voters.]
      Consider a clause voter and its twin in $V_j=\{v_j^h,\hat{v}_j^h\colon h \in [3]\}$ for some $j \in [m_\varPhi]$.
      Each nominee in~$C \setminus (A_j \cup B_j \cup C_j)$ gains exactly $t-1$ points from these voters, due to the ``quasi-reverse'' ordering of the candidates in these votes.
      A nominee in~$C_j$ gains two additional points for such a voter pair, since it precedes all nominees of~$A_j$ and of~$B_j$ in both votes (and precedes every other nominee in exactly one vote within the pair); hence, such a nominee gains $t+1$ from these two voters.

      To calculate the points obtained by nominees of~$A_j \cup B_j$ in all six voters in~$V_j$, define $s(a_j^h\mid b_j^{h'})$ as~$1$ if $a_j^h$ precedes $b_j^{h'}$ in four votes (and follows it in two votes) among those in~$V_j$, and as~$-1$ otherwise, i.e., if  $a_j^h$ precedes $b_j^{h'}$ in two votes (and follows it in four votes) from~$V_j$; then $s(a_j^h\mid b_j^{h'})$ sums up the extra points obtained by~$a_j^h$ due to its comparison with~$b_j^{h'}$ in these votes.
      Furthermore, notice that each nominee in~$C_j$ subtracts one point per voter pair in these votes.
      Hence, if both $a_j^h$ and~$b_j^{h'}$ are nominated, then $a_j^h$ gains a total of
      \[3(t-1-|C_j \cap N|)+s(a_j^h \mid b_j^{h'})\] from all voters in~$V_j$;  analogously, candidate $b_j^{h'}$ gains a total of~$3(t-1-|C_j \cap N|)-s(a_j^h \mid b_j^{h'})$ from them.
      \item[Contribution of special voters.]
      With a similar argument, we get that each candidate other than~$p$ and~$q$ obtains exactly $t-1$ points from an arbitrary special voter and its twin. Moreover, $p$ obtains one additional point in total from special voters, while $q$ obtains one point less from them.
      \item[Contribution of guard voters.]
      Our %
      guard voters ensure that no candidate in~$L$ can win. %
      Together, they allocate $|R \cap N|-1+2|L \cap N|=2m_\varPhi+1+2n_\varPhi$ points to each nominee in~$R$, and $|L \cap N|-1=n_\varPhi-1$ points to each nominee in~$L$.
  \end{description}

  Summarizing the above, we can calculate the Borda score of each candidate, assuming that it is contained in some nomination~$N$. For a candidate~$a$ in some clause party~$A_j$, we let $s(a \mid B_j)$ denote the value~$s(a \mid b)$, where $b$ is the nominee of~$B_j$ in~$N$.
  Similarly, for a nominee of~$B_j$, we let $s(A_j \mid b)$ denote $s(a \mid b)$ for the nominee~$a$ of~$A_j$ in~$N$. We have the following.
  \begin{itemize}
      \item[$\bullet$] $p$ has score
      \begin{equation}
      \notag
      s_p=\overbrace{3 m_\varPhi(t-1)}^{\text{clause voters}}+\overbrace{3(t-1)+1}^{\text{special voters}}+\overbrace{(2m_\varPhi+1+2n_\varPhi)}^{\text{guard voters}}.
      \end{equation}
      \item[$\bullet$] $q$ has score $3 m_\varPhi(t-1)+3(t-1)-1+(2m_\varPhi+1+2n_\varPhi)=s_p-2$.
      \item[$\bullet$] A nominee $a \in A_j$ for some $j \in [m_\varPhi]$ has score
      \begin{align}
      3 m_\varPhi & (t-1)+\overbrace{3(t-1-|C_j \cap N|)+s(a \mid B_j)}^{\text{voters in } V_j}+\overbrace{(2m_\varPhi+1+2n_\varPhi)}^{\text{guard voters}}
      \notag
      \\
      \notag
      & = s_p -3|C_j \cap N|+ s(a \mid B_j) -1.
      \end{align}
      \item[$\bullet$] By the same arguments, a nominee $b \in B_j$ for some $j \in [m_\varPhi]$ has score $s_p-3|C_j \cap N| -s(A_j \mid b) -1$.
      \item[$\bullet$] Each candidate $\ell \in L \cap N$ has score
      \begin{align}
      \notag
      3(m_\varPhi-1)&(t-1)+\overbrace{6(t+1)}^{\text{voters in $V(\ell)$}}+\overbrace{(n_\varPhi-1)}^{\text{guard voters}}
      \\
      \notag
      &= s_p-(2m_\varPhi+2+n_\varPhi)+11 \leq s_p-1,
      \end{align}
      where $V(\ell)$ denotes the set of clause voters corresponding to clauses that contain~$\ell$ as a
      literal candidate; note that $|V(\ell)|=6$ by our restrictions on~$\varPhi$.
      In the inequality, we used the assumption that $n_\varPhi+2m_\varPhi\geq 10$.
  \end{itemize}

  \proofsubparagraph{Sketch of correctness.}
  The crucial idea underlying the construction is the following: if each literal party nominates candidates such that the set~$C_j$ of literal candidates contains at least one nominee for each clause~$K_j$, then $p$ is the unique Borda winner with score~$s_p$: $q$ has score~$s_p-2$, variable parties have score at most~$s_p-1$, and due to our condition on~$C_j$, each clause party obtains at most $s_p-3$ points.
  By contrast, if literal candidates are nominated in a way that some~$C_j$ does not contain any nominees, then one of the nominees of~$A_j$ and~$B_j$ attains score~$s_p$, tying with~$p$, while the other attains only~$s_p-2$; under optimistic or expected utilities, these two parties exhibit the cyclic behavior illustrated in \Cref{fig:Plurality-cycle} (see also
  \ifshort
  the illustration in the supplementary material), \else
  \Cref{fig:Borda:strategy-cycle} in \Cref{app:proof:thm:borda-nash}),
  \fi
  preventing Nash stability. Hence, a Nash-stable nomination exists for~$\EE$ exactly if it is possible to choose the nominated literals in a way that each clause has at least one nominated literal, i.e., $\varPhi$ is satisfiable.

\proofsubparagraph{Condensing voters.}
  Finally, we ``condense'' all clause voters into $24$~voters. We create an auxiliary graph~$H$ over the clauses in which two clauses are adjacent if they share a literal. Every clause has degree at most~$3$ in~$H$, so we can find a proper $4$-coloring of~$H$ in polynomial time. Clauses in the same color class have pairwise disjoint literal sets, which allows us to replace all their clause voters with a single sextet of condensed clause voters.
\end{proofsketch}

\prooftoappendix{thm:borda-nash}{\thmbordanash*}{
\begin{proof}
  Membership in~\NP follows from \Cref{prop:Nash-existence}; we prove \NPhness by a reduction from \BalancedSat.
  We first prove statement~(a).

  \smallskip
  \proofsubparagraph{\textbf{Construction.}}
  Let $\varPhi$ be an input formula with $n_\varPhi$ variables $x_1, \ldots, x_{n_\varPhi}$ and $m_\varPhi$ clauses $K_1, \ldots, K_{m_\varPhi}$.
  Without loss of generality, we assume that $n_\varPhi+2m_\varPhi\geq 10$.
  From $\varPhi$ we construct an instance of Borda-\probName{Nash-Existence}.
  For each variable~$x_i$, we create a \emph{variable party} $P_i=\{x_i, \ol{x}_i\}$, containing two
  \emph{literal candidates} corresponding to~$x_i$.
  For each clause~$K_j$, we create two \emph{clause parties}, $A_j=\{a_j^1,a_j^2\}$ and~$B_j=\{b_j^1,b_j^2\}$.
  Moreover, we additionally create two \emph{special candidates}, $p$ and~$q$, both forming a singleton party.
  Let $L$ denote the set of candidates in variable parties (i.e., the set of all
  literal candidates), and $R$ the set of the remaining candidates; we let $C=L \cup R$.
  Furthermore, for each
  $j \in [m_\varPhi]$, we let $C_j$ denote the set of all
  literal candidates corresponding to the literals
  contained in clause~$K_j$; note that $C_j$ is a set of three candidates in the constructed election
  $\EE = (C,V,\P)$ who do not form a party.

  To define~$V$, we create three \emph{clause voters},~$v_j^1$, $v_j^2$, and~$v_j^3$, for each clause~$K_j$; a \emph{guard voter}~$w$; and three additional  \emph{special voters},~$u^1$, $u^2$, and~$u^3$.
  We further create a \emph{twin} for each of these voters, denoting by~$\hat v$ the twin of
  voter~$v$.
  The preferences of the clause voters are defined as:
  \allowdisplaybreaks
  \begin{equation}
  \label{eq:pref-borda-clause-voters}
  \begin{split}
    v_j^1 &\colon \ora{C_j}\,\, a_j^1\, b_j^1\, a_j^2\, b_j^2\, \,\ora{C \setminus (A_j \cup B_j \cup C_j)};
    \\
    \hat{v}_j^1 &\colon
    \ola{C \setminus (A_j \cup B_j \cup C_j)} \,\, \ola{C_j}\,\, a_j^1\, b_j^1\, a_j^2\, b_j^2;
    \\
    v_j^2 &\colon \ora{C_j}\,\, b_j^2\, a_j^1\, a_j^2\, b_j^1\, \,\ora{C \setminus (A_j \cup B_j \cup C_j)};
    \\
    \hat{v}_j^2 &\colon \ola{C \setminus (A_j \cup B_j \cup C_j)} \,\, \ola{C_j}\,\, b_j^2\, a_j^1\, a_j^2\, b_j^1;
    \\
    v_j^3 &\colon \ora{C_j}\,\, b_j^1\, a_j^2\, b_j^2\, a_j^1\, \,\ora{C \setminus (A_j \cup B_j \cup C_j)};
    \\
    \hat{v}_j^3 &\colon \ola{C \setminus (A_j \cup B_j \cup C_j)} \,\, \ola{C_j}\,\, b_j^1\, a_j^2\, b_j^2\, a_j^1.
    \end{split}
    \end{equation}
    The preferences of the special and guard voters and their twins are:
    \begin{align*}
    u^1, u^2 &\colon p\, q \, \, \ora{C \setminus \{p,q\}};
    \qquad&
    u^3 &\colon q\, p \, \,\ora{C \setminus \{p,q\}};
    & \qquad w &\colon \ora{R} \,\, \ora{L};
    \\
    \hat{u}^1, \hat{u}^2 &\colon
    \ola{C \setminus \{p,q\}}\, \, p\, q ;
    \qquad&
    \hat{u}^3 &\colon \ola{C \setminus \{p,q\}}\, \, q\, p;
    & \qquad
    \hat{w} &\colon \ola{R} \,\, \ola{L}.
  \end{align*}

  Let us compute the Borda score of each possible nominee in some reduced election
  $\EE(N) = (N,V)$.
  There are $t=n_\varPhi+2m_\varPhi+2$ parties in total;
  set~$R$ is the disjoint union of exactly $2m_\varPhi+2$ parties while $L$ is the disjoint union of exactly $n_\varPhi$ parties.
  \begin{description}
      \item[Contribution of clause voters.]
      Consider a clause voter and its twin in $V_j=\{v_j^h,\hat{v}_j^h\colon h \in [3]\}$ for some $j \in [m_\varPhi]$.
      Each nominee in~$C \setminus (A_j \cup B_j \cup C_j)$ gains exactly $t-1$ points from these voters, due to the ``quasi-reverse'' ordering of the candidates in these votes.
      A nominee in~$C_j$ gains two additional points for such a voter pair, since it precedes all nominees of~$A_j$ and of~$B_j$ in both votes (and precedes every other nominee in exactly one vote within the pair); hence, such a nominee gains $t+1$ from these two voters.

      To calculate the points obtained by nominees of~$A_j \cup B_j$ in all six voters in~$V_j$, define $s(a_j^h\mid b_j^{h'})$ as~$1$ if $a_j^h$ precedes $b_j^{h'}$ in four votes (and follows it in two votes) among those in~$V_j$, and as~$-1$ otherwise, i.e., if  $a_j^h$ precedes $b_j^{h'}$ in two votes (and follows it in four votes) from~$V_j$; then $s(a_j^h\mid b_j^{h'})$ sums up the extra points obtained by~$a_j^h$ due to its comparison with~$b_j^{h'}$ in these votes.
      Furthermore, notice that each nominee in~$C_j$ subtracts one point per voter pair in these votes.
      Hence, if both $a_j^h$ and~$b_j^{h'}$ are nominated, then $a_j^h$ gains a total of~$3(t-1-|C_j \cap N|)+s(a_j^h \mid b_j^{h'})$ from all voters in~$V_j$, while $b_j^{h'}$ gains a total of~$3(t-1-|C_j \cap N|)-s(a_j^h \mid b_j^{h'})$ from them.
      \item[Contribution of special voters.]
      With a similar argument, we get that each candidate other than~$p$ and~$q$ obtains exactly $t-1$ points from an arbitrary special voter and its twin. Moreover, $p$ obtains one additional point in total from special voters, while $q$ obtains one point less from them.
      \item[Contribution of guard voters.]
      Our pair of guard voters will ensure that no candidate in~$L$ can become a winner. Note that each candidate in~$R$ gains exactly $|R \cap N|-1+2|L \cap N|=2m_\varPhi+1+2n_\varPhi$ points from them, while each candidate in~$L$ gains $|L \cap N|-1=n_\varPhi-1$ points from them.
  \end{description}

  Summarizing the above, we can calculate the Borda score of each candidate, assuming that it is contained in some nomination~$N$. For a candidate~$a$ in some clause party~$A_j$, we let $s(a \mid B_j)$ denote the value~$s(a \mid b)$, where $b$ is the nominee of~$B_j$ in~$N$.
  Similarly, for a nominee of~$B_j$, we let $s(A_j \mid b)$ denote $s(a \mid b)$ for the nominee~$a$ of~$A_j$ in~$N$. We have the following.
  \begin{itemize}
      \item[$\bullet$] $p$ has score
      \begin{equation}
      \label{eq:Borda:a:pscore}
      s_p=\overbrace{3 m_\varPhi(t-1)}^{\text{clause voters}}+\overbrace{3(t-1)+1}^{\text{special voters}}+\overbrace{(2m_\varPhi+1+2n_\varPhi)}^{\text{guard voters}}.
      \end{equation}
      \item[$\bullet$] $q$ has score $3 m_\varPhi(t-1)+3(t-1)-1+(2m_\varPhi+1+2n_\varPhi)=s_p-2$.
      \item[$\bullet$] A nominee $a \in A_j$ for some $j \in [m_\varPhi]$ has score
      \begin{align}
      3 m_\varPhi & (t-1)+\overbrace{3(t-1-|C_j \cap N|)+s(a \mid B_j)}^{\text{voters in } V_j}+\overbrace{(2m_\varPhi+1+2n_\varPhi)}^{\text{guard voters}}
      \label{eq:Borda:a:Ajscore}
      \\
      \notag
      & = s_p -3|C_j \cap N|+ s(a \mid B_j) -1.
      \end{align}
      \item[$\bullet$] By the same arguments, a nominee $b \in B_j$ for some $j \in [m_\varPhi]$ has score $s_p-3|C_j \cap N| -s(A_j \mid b) -1$.
      \item[$\bullet$] Each candidate $\ell \in L \cap N$ has score
      \begin{align}
      \notag
      3(m_\varPhi-1)&(t-1)+\overbrace{6(t+1)}^{\text{voters in $V(\ell)$}}+\overbrace{(n_\varPhi-1)}^{\text{guard voters}}
      \\
      \label{eq:Borda:a:Lscore}
      &= s_p-(2m_\varPhi+2+n_\varPhi)+11 \leq s_p-1,
      \end{align}
      where $V(\ell)$ denotes the set of clause voters corresponding to clauses that contain~$\ell$ as a
      literal candidate; note that $|V(\ell)|=6$ by our restrictions on~$\varPhi$.
      In the inequality, we used the assumption that $n_\varPhi+2m_\varPhi\geq 10$.
  \end{itemize}

  Now, we are ready to show statement~(a): The nomination game for the constructed election with optimistic or expected utility functions admits a Nash equilibrium if and only if $\varPhi$ is satisfiable.

  First, assume that $\varPhi$ is satisfied by some truth assignment~$\tau^*$. We create a nomination~$N$ as follows. Each variable party~$P_i$ nominates the
  literal candidate corresponding to the literal of~$x_i$ that is true under~$\tau^*$.
  Clause parties nominate some arbitrary fixed member. %
  The Borda score of~$p$ and~$q$ are~$s_p$ and~$s_p-2$, as calculated above.
  The score of each variable party is at most~$s_p-1$, as we have already proved, in all nominations.
  Finally, observe that irrespective of how clause parties choose their nominees, they can obtain a Borda score of at most $s_p-3|C_j \cap N|$, as shown above (recall that $|s(a \mid b)| \leq 1$ for any two candidates $a \in A_j$ and $b \in B_j$).
  Since each clause contains a true literal under~$\tau^*$, we know that $|C_j \cap N| \geq 1$ for each $j \in [m_\varPhi]$.
  This guarantees that each clause party obtains a score of at most~$s_p-3$, irrespective of their choice of their nominee (assuming that variable parties' nominees are fixed).

  Therefore, $p$ is the unique winner in the reduced election over~$N$, and moreover, no party can secure winning by a deviation. Therefore, no party has a successful
  Nash deviation under optimistic or expected utilities, since such utilities ensure that becoming a winner raises the obtained utility score of a party.
  Hence, nomination~$N$ is a
  Nash equilibrium for our constructed nomination game~$I$.

\smallskip
  For the other direction, assume now that~$I$  admits a nomination~$N$ that is a Nash equilibrium.
  We claim that $C_j \cap N \neq \emptyset$ must hold for all $j \in [m_\varPhi]$.
  Assume for a contradiction that $C_j \cap N=\emptyset$ for some~$j$. Let $a$ and~$b$ denote the nominee of~$A_j$ and~$B_j$, respectively, in~$N$.
  Observe that if  $s(a \mid b) = 1$, then $a$ receives a Borda score of~$s_p$, so wins the reduced election; the score of~$b$ then is $s_p-2$, so $b$ is not among the winners.
  Analogously, if $s(a \mid b) =-1$, then $b$ is a winner but $a$ is not.
  The key observation we use is that depending on the nominees ${a \in \{a_j^1,a_j^2\}}$ and~$b \in \{b_j^1,b_j^2\}$, the nonwinning party~$A_j$ or~$B_j$ always has a deviation by switching its nominated candidate to its other member; this can be validated by checking  the value of ${s(a \mid b)}$ for each possible nomination, as displayed in \Cref{fig:Borda:strategy-cycle}.
  Therefore, irrespective of the nominees of~$A_j$ and~$B_j$ in~$N$, the nonwinning party (either~$A_j$ or~$B_j$) has a Nash deviation that makes it a winning party; under optimistic or expected utilities, this yields a successful Nash deviation, contradicting our assumption that $N$ is a Nash equilibrium.
  This proves that for each $j \in [m_\varPhi]$, we have $C_j \cap N \neq \emptyset$.
  Therefore, setting to true each literal
  corresponding to the literal candidate nominated by some variable party, it follows that the obtained truth assignment guarantees at least one true literal in each clause, that is, satisfies~$\varPhi$.
  This completes the proof of our claim, showing the correctness of our reduction for statement~(a).

  \begin{figure}
      \centering
  \resizebox{\columnwidth}{!}{
  \begin{tikzpicture}[
    box/.style={
        rectangle, rounded corners, draw=black, thick,
        minimum width=3.8cm, minimum height=1.1cm,
        align=center, font=\small
    },
    arr/.style={
        -{Latex[length=3mm]}, thick
    },
    every node/.style={font=\small}
]

\node[box] (B1) at (0,2)  {$a=a_j^1,\ b=b_j^1 $: $ s(a\mid b)=1$ \\ $A_j$ is a winner, $B_j$ is not.};
\node[box] (B2) at (5.5,2)  {$a=a_j^1,\ b=b_j^2 $: $ s(a\mid b)=-1$ \\ $B_j$ is a winner, $A_j$ is not.};
\node[box] (B3) at (5.5,0)  {$a=a_j^2,\ b=b_j^2 $: $ s(a\mid b)=1$ \\ $A_j$ is a winner, $B_j$ is not.};
\node[box] (B4) at (0,0)  {$a=a_j^2,\ b=b_j^1$: $s(a\mid b)=-1$ \\ $B_j$ is a winner, $A_j$ is not.};

\draw[arr] (B1) -- (B2) node[midway, above] {$B_j$ deviates};
\draw[arr] (B2) -- (B3) node[midway, right] {$A_j$ deviates};
\draw[arr] (B3) -- (B4) node[midway, below,yshift=-2pt] {$B_j$ deviates};
\draw[arr] (B4) -- (B1) node[midway, left]  {$A_j$ deviates};

\end{tikzpicture}
}
  \caption{%
    Nomination strategies for clause parties~$\pmb{A_j}$ and~$\pmb{B_j}$}
\label{fig:Borda:strategy-cycle}
\end{figure}
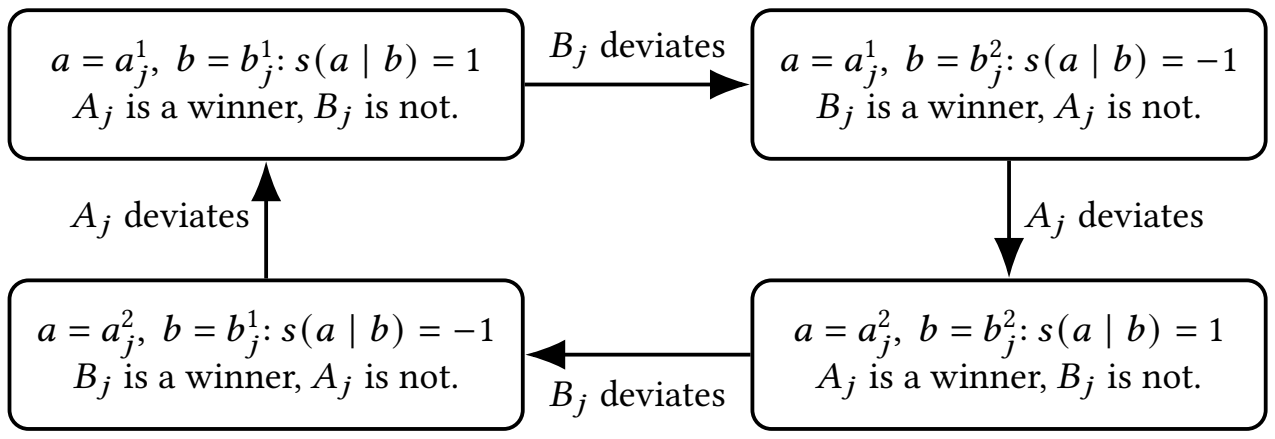

  \medskip
  Let us now turn our attention to statement~(b), dealing with the case when utilities are pessimistic. We modify the previous construction as follows.
  We
  remove special candidate~$q$ and instead add four
  new special candidates in addition to~$p$,
  thus creating two parties, $P=\{p,p^1,p^2\}$ and $Q=\{q^1,q^2\}$.
  The candidate sets~$C$ and~$R$ are updated accordingly, so that they now include
  the members of~$P \cup Q$.
  Note that the number~$t$ of parties remains unchanged, and it still holds that $R$ is the disjoint union of $2m_\varPhi+2$ parties.
  Observe that the constructed party structure is as promised in statement~(b).

  The preferences of all clause and guard voters, as well as those of their twins, remain intact. However, we discard the original special voters and their twins, and replace them with twelve newly defined \emph{special voters} as follows.
  We create $u^1$, $u^2$, and $u^3$ and their corresponding twins, $\hat{u}^1$, $\hat{u}^2$, and $\hat{u}^3$; these voters will appear with multiplicity~$2$ each.
  In addition, we create ten \emph{tuning voters}: $z$ and its twin~$\hat{z}$, who both will appear with multiplicity~$5$.
  The preferences of the special voters are as follows:
    \allowdisplaybreaks
  \begin{equation}
  \label{eq:pref-Borda-special-voters}
  \begin{aligned}
    2 \mytimes && u^1 & \colon
    p\,\, p^1\, q^1\, p^2\, q^2\, \,\ora{C \setminus (P \cup Q)};
    \\
    2 \mytimes && \hat{u}^1 &\colon
    \ola{C \setminus (P \cup Q)} \,\, p\,\, p^1\, q^1\, p^2\, q^2;
    \\
    2 \mytimes && u^2 &\colon p\,\, q^2\, p^1\, p^2\, q^1\, \,\ora{C \setminus (P \cup Q)};
    \\
    2 \mytimes && \hat{u}^2 &\colon \ola{C \setminus (P \cup Q)} \,\, p\,\, q^2\, p^1\, p^2\, q^1;
    \\
    2 \mytimes && u^3 &\colon p\,\, q^1\, p^2\, q^2\, p^1\, \,\ora{C \setminus (P \cup Q)};
    \\
    2 \mytimes && \hat{u}^3 &\colon \ola{C \setminus (P \cup Q)} \,\, p\,\, q^1\, p^2\, q^2\, p^1;
    \end{aligned}
    \end{equation}
    The preferences of the tuning voters are as follow:
    \begin{align*}
    5 \mytimes \quad & z \colon
    q^1 \, q^2 \, p\,\, \ora{C \setminus (\{p\} \cup Q)}; \\
    5 \mytimes \quad & \hat{z} \colon \ola{C \setminus (\{p\} \cup Q)}
    \, \,  q^1 \, q^2 \, p.
  \end{align*}

  Let us analyze the effect of the newly introduced voters.
  \begin{description}
      \item[Contribution of special voters.]
      In a pair of an arbitrary special voter and its twin, each nominee in $C \setminus (P \cup Q)$ gains $t-1$ points in total.
      If $p$ is nominated, then it obtains one extra point, while the nominee of~$Q$ obtains one point less, for each such pair of voters.%
      If candidates~$p^{h} \in P$ and ~$q^{h'} \in Q$ are nominated, then (similarly to the behavior of nominees of clause parties) the obtained score of~$p^h$ from all twelve special voters can be calculated as $6(t-1)+2 \cdot s(p^h \mid q^{h'})$, where $s(p^h \mid q^{h'})$ is defined as~$1$ if exactly two voters in~$\{u^1,u^2,u^3\}$ prefer~$p^h$ to~$q^{h'}$, and as~$-1$ otherwise, i.e., if exactly two voters in~$\{u^1,u^2,u^3\}$ prefer~$q^{h'}$ to~$p^{h}$.
      Similarly, the score of~$q^{h'}$ gained from all twelve special voters is $6(t-1)-2 \cdot s(p^h \mid q^{h'})$.
      \item[Contribution of tuning voters.]
      If $p$ is not nominated, then every nominee obtains exactly $t-1$ points from a pair of tuning voters. By contrast, if $p$ is nominated, then it obtains $t-2$ points from such a pair of voters, while the nominee of~$Q$ obtains $t$ points, and all remaining nominees gain~$t-1$ points.
  \end{description}

  The Borda score of each nominee in some nomination~$N$
  can be calculated similarly as in the reduction for statement~(a).
  Note that the contribution of the original special voters to the score of some candidate~$c \notin P \cup Q$, which was $3(t-1)$ points, increases now to~$11(t-1)$ due to the twelve special voters and ten tuning voters.
  Therefore, we obtain the following Borda scores:
  \begin{itemize}
      \item[$\bullet$] If $p$ is nominated, then we get the following:
        \begin{itemize}
         \item[(i)]
          The score of~$p$ is
          \[
          s'_p = \overbrace{3m_\varPhi(t-1)}^{\text{clause voters}} + \overbrace{6(t-1)+6}^{\text{special voters}} + \overbrace{5(t-2)}^{\text{tuning voters}} +\overbrace{(2m_\varPhi+1+2n_\varPhi)}^{\text{guard voters}}.
          \]
          Note that $s'_p=s_p+8(t-1)$ for the value~$s_p$ defined
          in~(\ref{eq:Borda:a:pscore}).
         \item[(ii)]
          The score of the nominee of~$Q$ is      \[
          3m_\varPhi(t-1) + 6(t-1)-6 + 5t +(2m_\varPhi+1+2n_\varPhi) = s'_p-2.
          \]
        \end{itemize}
      \item[$\bullet$]  If the nominee of~$P$ is $p^h \neq p$ and the nominee of~$Q$ is $q^{h'}$ for some $h,h' \in [2]$, then we get the following:
        \begin{itemize}
         \item[(i)]
          The score of~$p^h$ is
          \begin{align}
          \notag
          \overbrace{3m_\varPhi (t-1)}^{\text{clause voters}}  + \overbrace{6(t-1)+2 s(p^h \mid q^{h'})}^{\text{special voters}} + \!\! & \overbrace{5(t-1)}^{\text{tuning voters}}  \!
          +\overbrace{(2m_\varPhi+1+2n_\varPhi)}^{\text{guard voters}} \\
          &  = s'_p-1+2s(p^h \mid q^{h'}).
          \label{eq:Borda:b:Phscore}
          \end{align}
         \item[(ii)]
          The score of~$q^{h'}$ is, analogously,  \begin{equation}
          \label{eq:Borda:b:Qhscore}
          s'_p-1-2s(p^h \mid q^{h'}).
          \end{equation}
        \end{itemize}

      \item[$\bullet$] A nominee $a \in A_j$ for some $j \in [n_\varPhi]$ has its score increased by $8(t-1)$ as compared to the value in~(\ref{eq:Borda:a:Ajscore}), that is, the score of~$a$ is
      \[s'_p-3|C_j \cap N| + s(a \mid B_j) -1 \leq s'_p -3.\]
      \item[$\bullet$] A nominee $b \in B_j$ for some $j \in [m_\varPhi]$ has score $s'_p-3|C_j \cap N| -s(A_j \mid b) -1\leq s'_p -3$ by the same arguments.
      \item[$\bullet$] Each candidate $\ell \in L \cap N$ has score at most~$s'_p-1$, using the same arguments as
        in~(\ref{eq:Borda:a:Lscore}).
  \end{itemize}

   We can now prove the correctness of the reduction by showing that the constructed nomination game with pessimistic utilities admits a Nash equilibrium if and only if $\varPhi$ is satisfiable.

   Assume first that $\varPhi$ is satisfiable.
   We define the nomination~$N$ almost exactly as in our reduction for statement~(a), with the only modification that we fix the nominee of~$Q$ as~$q_1$ (in fact, $q_2$ would work as well).
   Using the above calculations for the Borda scores of the nominees, we can use exactly the same arguments as in the proof for statement~(a) to show that $N$ admits no Nash deviation that would make a party other than~$P$ a winner.
   Thus, under pessimistic utilities, $N$ is a Nash equilibrium.

   Assume now that the constructed nomination game with pessimistic utilities admits a nomination~$N$ that is a Nash equilibrium.
   We first show that $p \in N$.
   Assume for the sake of contradiction that $P$ nominates another candidate, say $p^h$ for some $h \in [2]$.
   Then regardless of which
   candidate $q^{h'}$ party~$Q$ nominates, the scores of $p^h$ and $q^{h'}$ as calculated in~(\ref{eq:Borda:b:Phscore}) and~(\ref{eq:Borda:b:Qhscore}) imply that exactly one of these parties is a unique winner of the election with score~$s'_p+1$; recall that $s(p^h \mid q^{h'}) \in \{-1,1\}$, and that no candidate in~$C \setminus (P \cup Q)$ can obtain a score higher than~$s'_p-1$.
   The party in~$\{P,Q\}$ that is not winning has score~$s'_p-1$; however, by switching its nominee, it can flip the sign of~$s(p^h \mid q^{h'})$, which ensures that it becomes the unique winner---in other words, these parties exhibit the same behavior as shown in \Cref{fig:Borda:strategy-cycle} (with parties $P,Q$ and candidates $p^1,p^2,q^1,q^2$ taking the roles of parties $A_j,B_j$ and candidates $a_j^1,a_j^2,b_j^1,b_j^2$, respectively).
   This contradicts our assumption that $N$ is a Nash equilibrium; and this contradiction proves $p \in N$.

   Observe now that
   since $p \in N$, the scores obtained by each party, as calculated above, are increased by exactly $8(t-1)$, compared to the corresponding values in the proof for statement~(a).
   If $P$ were not the unique winner of the reduced election (that is, if its
   pessimistic utility were zero), then it would have a successful Nash deviation: Depending on the nominee~$q^{h'}$ of~$Q$ in~$N$, it can switch to
   a candidate~$p^h \in \{p^1,p^2\}$ such that $s(p^h \mid q^{h'})=1$, which secures $s'_p+1$ points for~$P$, making it the unique winner.
   Since $N$ is a Nash equilibrium, however, $P$ must be a unique winner of the reduced election.
   Therefore, the same arguments as we used in the proof of statement~(a) can be applied to show that $C_j \cap N\neq \emptyset$ must hold for each $j \in [m_\varPhi]$, which in turn guarantees that $\varPhi$ is satisfiable.
   This completes the correctness of our reduction for statement~(b).

   \smallskip
   It remains to see that both of our results hold up even if the number of voters is a constant.
   To this end, we are going to modify the clause voters in a way that every candidate's Borda score decreases by the same amount in all nominations, which guarantees that the integrity of the proofs are maintained.

   To define the new clause voters' preferences, we are going to construct an auxiliary graph~$H$ over the clauses of~$\varPhi$ in which two clauses are adjacent if and only if they share a common literal.
   Note that since each variable occurs exactly twice, and each clause contains three literals, every clause has at most three neighbors in~$H$;
   this implies that $H$ is $4$-colorable by a greedy method.
   Let
   $\K_1,\dots,\K_4$ be the corresponding partitioning of the clauses in~$\varPhi$ into four color classes.
   Consider now some fixed color class~$\K_h$, $h \in [4]$.
   Note that the candidate sets in~$\{C_j\colon K_j \in \K_h\}$ are pairwise disjoint due to the coloring of~$H$.
   Let us fix some ordering over these clauses, and let
   $j_1^h,\dots,j_{n_h}^h$ denote their indices.
   For each clause $K_j$, we define the six key series---used in the preferences of the original clause voters---as follows:
   \begin{align*}
   S_j^1 &= \ora{C_j}\,\, a_j^1\, b_j^1\, a_j^2\, b_j^2; \qquad
   \wt{S_j}^1 = \ola{C_j}\,\, a_j^1\, b_j^1\, a_j^2\, b_j^2;
   \\
   S_j^2 & = \ora{C_j}\,\, b_j^2\, a_j^1\, a_j^2\, b_j^1; \qquad
   \wt{S_j}^2 = \ola{C_j}\,\, b_j^2\, a_j^1\, a_j^2\, b_j^1;
   \\
   S_j^3 & = \ora{C_j}\,\, b_j^1\, a_j^2\, b_j^2\, a_j^1; \qquad
   \wt{S_j}^3 = \ola{C_j}\,\, b_j^1\, a_j^2\, b_j^2\, a_j^1.
   \end{align*}

   Moreover, let
   $\mathcal{S}^h = \bigcup_{K_j \in \K_h} \left(A_j \cup B_j \cup C_j\right)$.
   We are now ready to
   define three pairs of \emph{condensed clause voters} for each color class $h \in [4]$, denoted by  $w_r^h$ and $\hat{w}_r^h$, $r \in [3]$, with preferences as follows:
  \begin{align*}
    w_r^h &\colon S^r_{j^h_1} \,\cdots \, S^r_{j^h_{n_h}} \,\, \ora{C \setminus \mathcal{S}^h};
    \\
    \hat{w}_r^h &\colon  \ola{C \setminus \mathcal{S}^h} \,\,  \widetilde{S}^r_{j^h_{n_h}} \,\cdots \, \widetilde{S}^r_{j^h_{1}}
    \end{align*}

  Let us now analyze how these voters contribute to the
  scores of the nominees in some nomination.
   \begin{description}
       \item[Contribution of condensed clause voters.]
       A pair of condensed clause voters, $w_r^h$ and $\hat{w}_r^h$, contributes exactly $t-1$ points to each nominee in $C \setminus \mathcal{S}^h$.
       A nominee in $\bigcup_{K_j \in \K_h} C_j$, say in $C_{j^h_i}$, gains two additional points, since it precedes all nominees of~$A_{j^h_i}$ and of~$B_{j^h_i}$ in both votes.
       Finally, the nominee~$a$ of party $A_{j^h_i}$ and the nominee~$b$ of party~$B_{j^h_i}$ for some $i \in [n_h]$ obtain exactly $3(t-1-|C_{j^h_i} \cap N|)+s(a \mid b)$ and $3(t-1-|C_{j^h_i} \cap N|)-s(a \mid b)$ points, respectively, across all three pairs of condensed clause voters, $w_r^h$ and $\hat{w}_r^h$, for $r \in [3]$.
   \end{description}

   These observations imply that the Borda score of each nominee decreases by exactly $(3m_\varPhi-12)(t-1)$ points when compared to its score in the reductions for statements~(a) or~(b), proving that they remain correct after replacing all $3m_\varPhi$ clause voters and their twins with the three pairs of condensed
   clause voters defined above for each color class (a total of $24$ condensed clause voters).
   Thus we can conclude that statements~(a) and~(b) remain true even if the number of voters is $32$ or~$48$, respectively.
\end{proof}
}

\section{Condorcet-Consistent Voting Rules}
\label{sec:condorcet}
\appendixsection{sec:condorcet}

In this section, we will deal with nomination games for various Condorcet-consistent voting rules.
For  distinct candidates ${c,d\in C}$, let $W_\EE(c,d)$ denote the number of voters who prefer $c$ to $d$ in election~$\EE = (C,V,\P)$; we will omit the subscript when $\EE$ is clear from the context.%
If $W_\EE(c,d)>W_\EE(d,c)$, we say that $c$ \emph{defeats} $d$ in~$\EE$; if $W_\EE(c,d)=W_\EE(d,c)$, then $c$ and~$d$ are \emph{tied} in $\EE$.
A \emph{Condorcet winner} is a candidate that defeats all other candidates.
A voting rule is \emph{Condorcet-consistent} if it selects the Condorcet winner whenever there exists one (which, in this case, is unique).

For any rational number $\alpha \in [0,1]$, \citet{fal-hem-hem-rot:j:llull} defined
the \emph{Copeland$^\alpha$ voting rule}:
Given an election~$\EE = (C,V,\P)$, the \emph{Copeland$^\alpha$ score of a candidate~$c \in C$}, denoted by $\Cpl(c)$, is the number of candidates $d \neq c$ defeated by~$c$, plus $\alpha$ times the number of candidates $d \neq c$ tied with~$c$.
All candidates with maximum Copeland$^\alpha$ score are \emph{Copeland$^\alpha$ winners in~$\EE$}.
The voting rule obtained for $\alpha=1$ is also called the \emph{Llull rule}~\cite{hae-puk:j:electoral-writings-ramon-llull}, and the case of
$\alpha=\nicefrac12$ is often referred to as the \emph{Copeland rule}~\cite{cop:t:copeland}.

In \emph{Maximin voting}, the \emph{Maximin score of candidate~$c$} in~$\EE$ is $\MM_\EE(c)=\min_{d\in C \setminus \{ c\}}W_\EE(c,d)$.
All candidates with maximum $\MM$ score are \emph{Maximin winners in~$\EE$}.

Finally, we will consider the \emph{Schulze voting rule}~\cite{sch:j:schulze-voting}. Due to its many desirable axiomatic properties, this rule has been widely used in practice, for example by the Wikimedia Foundation, the Debian Vote Engine, Kubernetes, and the Pirate Parties in various countries, including Australia, Germany, and Sweden.
Determining Schulze winners is based on the path strengths among the candidates %
in the \emph{weighted majority graph (WMG)}. The WMG of an election $\EE$ is a directed graph $G(\EE)=(C,E)$ over~$C$ that contains an arc from some candidate~$c$ to another candidate~$d$ if and only if $c$ defeats~$d$; the weight of this arc is $D_\EE(c,d)=W_\EE(c,d)-W_\EE(d,c)$, i.e., the winning margin of $c$ over~$d$. %
For a subset $C'\subseteq C$ of candidates, $G(\EE(C'))$ denotes the WMG of the election reduced to the candidate set $C'$ (usually, we will consider $C'$ to be some nomination).
Note also that by deleting some candidates from~$\EE$, the set of arcs (and their weights) among the remaining candidates does not change.

A vertex $c$ in a directed graph $G$ is a \emph{source} if $G$ contains no arc whose endvertex is $c$. A candidate $d$ is \emph{reachable} from candidate~$c$ in~$G(\EE)$ if $G(\EE)$ contains a directed path from~$c$ to~$d$. %
For distinct candidates $c,d \in C$, define the \emph{path strength of a path~$p$} from $c$ to~$d$, denoted by $\str(p)$, to be the weight of a weakest (i.e., lightest) edge on~$p$.
Let
$\pi_{\EE}(c,d) = \max \{ \str(p)\colon \text{$p$ is a path from $c$ to~$d$}\}$
denote the \emph{strength of a strongest path from $c$ to~$d$}.
A candidate~$c$ is a \emph{Schulze winner of $\EE=(C,V)$} if for each $d \in C\setminus \{c\}$, we have $\pi_{\EE}(c,d) \geq \pi_{\EE}(d,c)$;
if $d$ is not a reachable from~$c$ in~$G(\EE)$, then we set $\pi_{\EE}(c,d)=0$.
There is always at least one Schulze winner, and there can be more than one.
Winners can be determined in polynomial time for all voting rules considered in this section; for Schulze, this was shown by \citet{sch:j:schulze-voting}, and given the WMG, all Schulze winners can even be computed in time nearly quadratic in the number of candidates~\cite{sor-vas-xu:c:fine-grained-complexity-schulze}.
Consequently, verifying Nash stability of a given nomination is in~\Poly for all three types of utilities.%

\subsubsection*{Copeland Rules}
\label{sec:copeland}

We first observe that \probName{Nash-Existence} for Copeland$^\alpha$ elections is \NPc for optimistic or expected utilities, by the same reduction used for Borda in \Cref{thm:borda-nash}.

\begin{restatable}[\linkproof{thm:Copeland:opt-exp}]{theorem}{thmCopelandoptexp}
    \label{thm:Copeland:opt-exp}
     For all~$\alpha \in [0,1]$, Copeland$^\alpha$-\probName{Nash-Existence} is \NPc under expected or optimistic utility functions, even if each party has size at most two and the number of voters is constant.
\end{restatable}
\prooftoappendix{thm:Copeland:opt-exp}{\thmCopelandoptexp*}{
\begin{proof}
    We use the same reduction as presented in the proof of statement~(a) of \Cref{thm:borda-nash} using a constant number of voters, additionally assuming without loss of generality that $n_\varPhi \geq 4$.
    Recall that in the constructed election, for each nomination~$N$, a nominee is a Borda winner if and only if it obtains the same Borda score as~$p$. Moreover, this happens if and only if it defeats $|L \cap N|+1$ nominees (those in~$L$ and one additional nominee), and is tied with all remaining nominees; all other nominees defeat at most~$|L \cap N|$ nominees and, importantly, get defeated by at least one nominee. Hence, a Borda winner obtains a Copeland$^\alpha$ score of $|L \cap N|+1+\alpha(|N \setminus L|-2)$, while a
    Borda nonwinner obtains a Copeland$^\alpha$ score of at most $|L \cap N|+\alpha(|N \setminus L|-2)$.
    Since \[|L \cap N|+1+\alpha(|N \setminus L|-2)>|L \cap N|+\alpha(|N \setminus L|-2)\]
    for all values of~$\alpha \in [0,1]$, we obtain that in all reduced elections,
    a nominee is a Borda winner if and only if it is a Copeland$^\alpha$ winner.
    Hence, the construction proves the result for the Copeland$^\alpha$ rules as well, under the same conditions.
\end{proof}
}

For pessimistic utility functions, we need a slightly more involved reduction, but the same intractability appears.

\begin{restatable}[\linkproof{thm:Copeland:pes}]{theorem}{thmCopelandpes}
\label{thm:Copeland:pes}
     Copeland$^{\,\alpha}$-\probName{Nash-Existence} is \NPc
     under pessimistic utility functions for every~$\alpha \in (0,1)$, even if each party has at most three members,%
     and the number of voters is constant.
\end{restatable}
\prooftoappendix{thm:Copeland:pes}{\thmCopelandpes*}{
\begin{proof}
  Membership in~\NP follows from \Cref{prop:Nash-existence}; we prove \NPhness by a reduction from \BalancedSat.

  \proofsubparagraph{\textbf{Construction.}}
  Let $\varPhi$ be an input formula with $n_\varPhi$ variables $x_1, \ldots, x_{n_\varPhi}$ and $m_\varPhi$ clauses $K_1, \ldots, K_{m_\varPhi}$.
  Without loss of generality, we assume that $n_\varPhi \geq 12$ and that $m_\varPhi$ is an even number
  (otherwise, we can add a copy~$\hat{\varPhi}$ of~$\varPhi$ with renamed variables and consider $\varPhi \wedge \hat{\varPhi}$ instead, thus doubling its number of variables and clauses).

  From $\varPhi$ we construct an instance of
  Copeland$^\alpha$-\probName{Nash-Existence}.
  For each variable~$x_i$, we create a \emph{variable party}~$P_i=\{x_i,\ol{x}_i\}$ containing two
  \emph{literal candidates} corresponding to~$x_i$.
  For each clause $K_j$ in~$\varPhi$, we create a
  \emph{clause candidate}~$a_j$ forming a singleton party,~$\{a_j\}$.
  Additionally, we create three \emph{special parties}, $P=\{p,p'\}$, $Q=\{q^0,q^1,q^2\}$, and $R=\{r^1,r^2\}$, and
  twelve \emph{dummy candidates}, $d_1,\dots,d_6$ and $d'_1,\dots,d'_6$.
  Each dummy candidate forms a singleton party, but we will use the sets $D_1=\{d_1,d_2,d_3\}$, $D_2=\{d_4,d_5,d_6\}$, $D=D_1 \cup D_2$, and $D'=\{d'_1,\dots,d'_6\}$.
  The number of parties is
  \[
  t = n_\varPhi+m_\varPhi + 3 + |D|+|D'| = n_\varPhi + m_\varPhi + 15.
  \]
  Denote the set of all candidates by~$C$.
  For each $j \in [m_\varPhi]$, we again let $C_j$ denote the set consisting of the three
  literal candidates corresponding to the literals
  that are contained in clause~$K_j$,
  and we let $L$ denote the set of all literal candidates.
  Furthermore, we arbitrarily fix an equal-sized partitioning $(A_1,A_2)$ of all clause candidates.

  We first give a construction with $2m_\varPhi+12$ voters; later on, we will explain how to achieve the result for a constant number of voters.
  Again, each voter~$v$ will have a twin denoted by~$\hat{v}$.
  Namely, we introduce two \emph{clause voters} $v_j$ and~$\hat{v}_j$ for each $j \in [m_\varPhi]$, six \emph{special voters} consisting of $u_1,u_2,u_3$ and their twins, and six \emph{tuning voters} $z_1,z_2,z_3$ and their twins. The preferences of the clause and tuning voters are defined as
  \begin{align*}
      v_j & \colon
      \ora{C_j}\, a_j\, \ora{L \setminus C_j} \, d'_2 \, d'_3 \cdots d'_5 \,\, \ora{C \setminus (L \cup \{a_j,d'_2,\dots,d'_5\})};
      \\
      \hat{v}_j & \colon
      \ola{C \setminus (L \cup \{a_j,d'_2,\dots,d'_5\})} \,\, \ola{C_j}\, a_j\, \ola{L \setminus C_j} \, d'_5 \, d'_4 \cdots d'_2 ;
      \\
      z_1 & \colon
      p' \, d'_2 \, d'_3  \, d'_1 \, p \,\, d'_4\, d'_5\, d'_6 \, \ora{D_2} \, \, \ora{C \setminus (P \cup D')};
      \\
      \hat{z}_1 & \colon
      \ola{C \setminus (P \cup D')} \, \,
      d'_6\, d'_5\, d'_4\, \ola{D_2}\,\, d'_1 \, p' \, d'_3 \, d'_2 \,  p;
      \\
      z_2,z_3 & \colon
      \ora{L} \, q^0 \, d'_2 \, d'_3 \, q^1 \, q^2\, R \, d'_1 \, \ora{D_1} \, \ora{A_1} \, \ora{D_2} \, \ora{A_2} \,\, \ora{P \cup \{d'_4,d'_5,d'_6\}};
      \\
      \hat{z}_2,\hat{z}_3 & \colon
      \ola{P \cup \{d'_4,d'_5,d'_6\})} \,\, \ola{D_2} \, \ola{A_2} \, \ola{D_1} \, \ola{A_1}  \, d'_3 \, d'_2 \, R \, q^1 \, q^2 \,  \ora{L} \, d'_1 \,
       q^0;
  \end{align*}
  while the preferences of the special voters are as below:
  \begin{align*}
    u_1 &\colon
    p\, q^0 \,\,
    q^1\, r^1\, q^2\, r^2\,\,
    p' \, \ora{L} \, \ora{D_1} \,\, \ora{C \setminus (P \cup Q \cup R \cup L \cup D_1)};
    \\
    \hat{u}_1 &\colon
    \ola{C \setminus (P \cup Q \cup R \cup L \cup D_1)} \,\,
    p\, q^0
    \,\, q^1\, r^1\, q^2\, r^2\,\,
    p' \, \ola{L} \, \ola{D_1};
    \\
    u_2 &\colon
    p\,\, r^2\, q^1\, q^2\, r^1\, \, p' \, \ora{L} \, \ora{D_1} \,\, \ora{C \setminus (P \cup \{q^1,q^2\} \cup R \cup L \cup D_1)};
    \\
    \hat{u}_2 &\colon
    \ola{C \setminus (P \cup \{q^1,q^2\} \cup R \cup L \cup D_1)} \,\, p
    \,\, r^2\, q^1\, q^2\, r^1 \,\,
     p' \, \ola{L} \, \ola{D_1};
    \\
    u_3 &\colon
    p\,\, r^1\, q^2\, r^2\, q^1 \,\, p' \, \ora{L} \, \ora{D_1} \,\, \ora{C \setminus (P \cup \{q^1,q^2\} \cup R \cup L \cup D_1)};
    \\
    \hat{u}_3 &\colon
    \ola{C \setminus (P \cup \{q^1,q^2\} \cup R \cup L \cup D_1)} \,\, p
    \,\, r^1\, q^2\, r^2\, q^1 \,\,
     p' \, \ola{L} \, \ola{D_1}.
    \end{align*}
    This completes the definition of our election~$\EE$ as an instance of \probName{Copeland$^\alpha$-Nash-Existence}.

    \smallskip

    \def\defeats{\,\rhd}
    \def\defdby{\,\lhd}
    \smallskip
    Let us first observe certain relationship among the candidates that follow directly from the voters' preferences. Let $N$ be some nomination from the parties. Given a nominee~$c$ in~$N$, we let its \emph{Copeland type} in $\EE(N)$ be $(n_{c \defeats },n_{c \defdby})$, where $n_{c \defeats}$ denotes the number of nominees in~$N$ defeated by~$c$
    in the reduced election~$\EE(N)$, and
    $n_{c \defdby}$ denotes the number of nominees in~$N$ that
    defeat~$c$ in the reduced election~$\EE(N)$.
    Recall that %
    $\Cpl_{\EE(N)}(c)=n_{c \defeats} + \alpha \cdot (t-n_{c \defeats} - n_{c \defdby})$, where $t$ is the number of parties, i.e., $t=|N|$.
    We need the following facts on the
    Copeland types of our nominees:
    \begin{itemize}
       \item If~$p \in N$, then $p$ defeats all candidates in~$Q \cup R \cup L \cup D_1$ due to the special voters, whereas $p$ is defeated by $d'_1,d'_2$, and $d'_3$ due to tuning voters~$z_1$ and~$\hat{z}_1$, and is tied with all other nominees.
         Note that $Q \cup R \cup L \cup D_1$ is the union of exactly
       $2+n_\varPhi + 3$ parties, so $p$ has Copeland type $(n_\varPhi+5,3)$ in~$\EE(N)$.
       Hence, we get
       \begin{equation}
       \label{eq:Cpl:score-p}
       \Cpl_{\EE(N)}(p) = n_\varPhi + 5 + \alpha \cdot (t-n_\varPhi-5-3).
       \end{equation}
       \item If $p' \in N$, then $p'$ defeats all nominees in~$L \cup D_1 \cup \{d'_2,d'_3\}$ due to the special voters and the tuning voters~$z_1$ and~$\hat{z}_1$,
         and in turn gets defeated by the two nominees in~$Q \cup R$; hence, $p'$ has Copeland type $(n_\varPhi+5,2)$ and,
         setting $s_p = \Cpl_{\EE(N)}(p)$,
       \begin{equation}
       \label{eq:Cpl:score-pprime}
       \Cpl_{\EE(N)}(p')=
       n_\varPhi + 5 + \alpha \cdot (t-n_\varPhi-5-2)=s_p+\alpha.
       \end{equation}
     \item The nominee~$a_j$ of a clause party defeats all nominated
       literal candidates in $L \setminus C_j$ as well as the dummy candidates $d'_2,\dots,d'_5$, and gets defeated by all nominees in $C_j \cap N$, due to the clause voters.
       Moreover, $a_j$ gets defeated by either all three nominees in~$D_1$ (if $a_j \in A_1$) or in~$D_2$ (if $a_j \in A_2$) due to the tuning voters~$z_2,z_3$, and their twins.
       Hence, $a_j$ has Copeland type $(n_\varPhi+5-|C_j \cap N|,3+|C_j \cap N|)$ in $\EE(N)$, and we get
       \begin{equation}
       \label{eq:Cpl:score-aj}
       \begin{split}
       \Cpl_{\EE(N)}(a_j)&=
       n_\varPhi + 5 -|C_j \cap N| + \alpha \cdot (t-n_\varPhi-5-3)\\
       &=s_p-|C_j \cap N|.
       \end{split}
       \end{equation}
     \item Candidates $q^1$, $q^2$, $r^1$, and $r^2$ exhibit the same behavior as we have already seen in the proof of \Cref{thm:borda-nash} (displayed there by the candidates in the clause parties $A_j$ and~$B_j$; recall \Cref{fig:Borda:strategy-cycle}).
       Hence, for some $q \in \{q^1,q^2\}$ and $r \in \{r^1,r^2\}$, we define a binary flag $s(q \mid r)$ as $1$ if $q$ precedes~$r$ in four of the special votes (and follows it in two), and as $0$ otherwise, i.e., if $q$ precedes~$r$ in two special votes (and follows it in four); we further define $s(r \mid q)=1-s(q \mid r)$.
       Then $s(q \mid r)=1$ if $q$ defeats $r$ in the reduced election if both are nominated, and $s(r \mid q)=1$ if $r$ defeats by~$q$ in~$\EE(N)$.
       Note also that, additionally, any nominee in~$\{q^1,q^2\} \cup R$ defeats all nominees in~$L \cup D_1 \cup \{p',d'_1\}$ and gets defeated by those in $\{p,d'_2,d'_3\}$.

       Assume that the nominees of $Q$ and~$R$ in~$N$ are $q \in \{q^1,q^2\}$ and $r \in R$.
       If $p \in N$, then
       $q$ has Copeland type \[(n_\varPhi + 4+s(q \mid r), 3+s(r \mid q)).\] %
       By contrast, if $p' \in N$, then
       $q$ has Copeland type \[(n_\varPhi+5+s(q \mid r),2+s(r \mid q)),\]
       Thus
       \begin{equation}
       \label{eq:Copeland:qscore}
       \Cpl_{\EE(N)}(q) =
       \left\{
       \begin{array}{@{\hspace{2pt}}ll@{}}
        n_\varPhi + 4+s(q \mid r) +
        \alpha \cdot (t-n_\varPhi-8)
        &
        \\
        \qquad \quad \qquad \qquad = s_p-1+s(q \mid r)
        & \text{if } p \in N,
        \\
        n_\varPhi + 5+s(q \mid r) +
        \alpha \cdot (t-n_\varPhi-8)
        &
        \\
        \qquad \quad \qquad \qquad = s_p+s(q \mid r)
        & \text{if } p' \in N.
       \end{array}
       \right.
       \end{equation}
       Analogous arguments give the following for the nominee~$r$:
       \begin{equation}
       \label{eq:Copeland:rscore}
       \Cpl_{\EE(N)}(r) =
       \left\{
       \begin{array}{@{\hspace{2pt}}ll@{}}
        s_p-1+s(r \mid q)
        & \text{if } p \in N,
        \\
        s_p+s(r \mid q)
        & \text{if } p' \in N.
       \end{array}
       \right.
       \end{equation}
       Note that if $Q$ nominates $q^0$, then it defeats the nominee~$r$ of~$R$. In this case, the Copeland$^\alpha$ score of~$r$ can still be calculated according to~(\ref{eq:Copeland:rscore}) by setting $s(r \mid q_0)=0$.
       \item All remaining nominees (that is, those in~$L \cup D \cup D' \cup \{q^0\}$) satisfy the following properties:
       \begin{enumerate}
       \item[(i)] Each of them gets defeated by at least three nominees: \\
         Each literal
         candidate in~$L \cap N$ is defeated by the nominees of all three special parties, each nominee in $D_1 \cup D' \cup \{q^0\}$ is defeated by all nominees in~$L$),
       and
       each nominee in~$D_2$ is defeated by the dummy candidates $d'_4,d'_5,$ and $d'_6$.
       \item[(ii)] Each of them defeats at most $n_\varPhi+4$ nominees:
       \\
       Each literal
       candidate $\ell \in L \cap N$ defeats the nominees in~$D_1 \cup D' \cup \{q^0\}$, as well as those of the clause parties $A_j$ for which $\ell \in C_j$ (by our assumptions on~$\varPhi$, three are exactly two such parties), amounting to at most $12<n_\varPhi+5$ nominees. Nominees in~$D_1$ defeat those in~$A_1$, while nominees in~$D_2$ defeat those in~$A_2$; since
       $\nicefrac{m_\varPhi}{2} = \nicefrac{2n_\varPhi}{3}$, the claim holds for all dummies in~$D$.
       Nominees in~$D'$ defeat a subset of the candidates in~$D_2 \cup P \cup Q \cup R$, which amounts to at most six candidates. Finally, $q^0$ defeats only the nominees in~$R \cup \{p'\} \cup D_1$, yielding at most five nominees.
       \end{enumerate}
       It follows that the Copeland type
       $(\tau_1,\tau_2)$ of any candidate $c \in L \cup D \cup D' \cup \{q^0\}$ is such that $\tau_1 < n_\varPhi+5$
       and $\tau_2\geq 3$. Recall that $p$ has type~$(n_\varPhi+5,3)$, implying that
       \begin{equation}
        \label{eq:Copeland:restscores}
           \Cpl_{\EE(N)}(c) <s_p \quad \text{ for each }c \in  L \cup D \cup D' \cup \{q^0\}.
       \end{equation}
    \end{itemize}

\proofsubparagraph{\textbf{Correctness of the construction.}}
We show that $\varPhi$ is satisfiable if and only if there exists a nomination for~$\EE$ that is a Nash equilibrium.

First, assume that $\varPhi$ admits a satisfying truth assignment; we create a corresponding nomination $N$ that contains all
literal candidates corresponding to true literals,
$q^0$ and $r^1$, as well as all clause and dummy candidates.
In this case, $p$ obtains score~$s_p$, while $q^0$, the literal candidates, and the dummy nominees score less than~$s_p$ points, by~(\ref{eq:Cpl:score-p}) and~(\ref{eq:Copeland:restscores}).
Candidate~$r^1$ obtains a score of~$s_p-1$, by~(\ref{eq:Copeland:rscore}).
Furthermore, since we defined $N$ based on a satisfying truth assignment, we know that $|C_j \cap N|>0$ for each $j \in [m_\varPhi]$.
As a consequence, each clause candidate obtains less than~$s_p$ points according to~(\ref{eq:Cpl:score-aj}).
Hence,
$p$ is the unique winner of $\EE(N)$.
Moreover, no party has a Nash deviation.
This is immediate for variable parties by~(\ref{eq:Copeland:restscores}), and also true for the special parties $Q$ and~$R$ by~(\ref{eq:Copeland:qscore}) and~(\ref{eq:Copeland:rscore}): Even though $Q$ is able to reach a score of~$s_p$ by nominating~$q^1$, pessimistic utilities ensure that this is not a successful deviation, as $Q$'s utility remains zero.
Hence, $N$ indeed is a Nash equilibrium.

Suppose now that some nomination~$N$ is a Nash equilibrium for~$\EE$.
We claim that $p' \notin N$.
To see this, assume for a contradiction that $p' \in N$.
Recall that $p'$ has score $s_p+\alpha$ by~(\ref{eq:Cpl:score-pprime}).
Observing~(\ref{eq:Copeland:qscore}) and~(\ref{eq:Copeland:rscore}), we get that irrespective of which candidates~$Q$ and~$R$ nominate in~$N$, one of these parties is not a unique winner, and that party has a Nash deviation that can achieve a score of $s_p+1>s_p+\alpha$ by defeating the other party in $\{Q,R\}$, thus becoming a unique winner.
We illustrate this in
Figure~\ref{fig:Copeland:strategy-cycle}.
This contradicts our assumption that $N$ is a Nash equilibrium, proving that $p' \notin N$.

  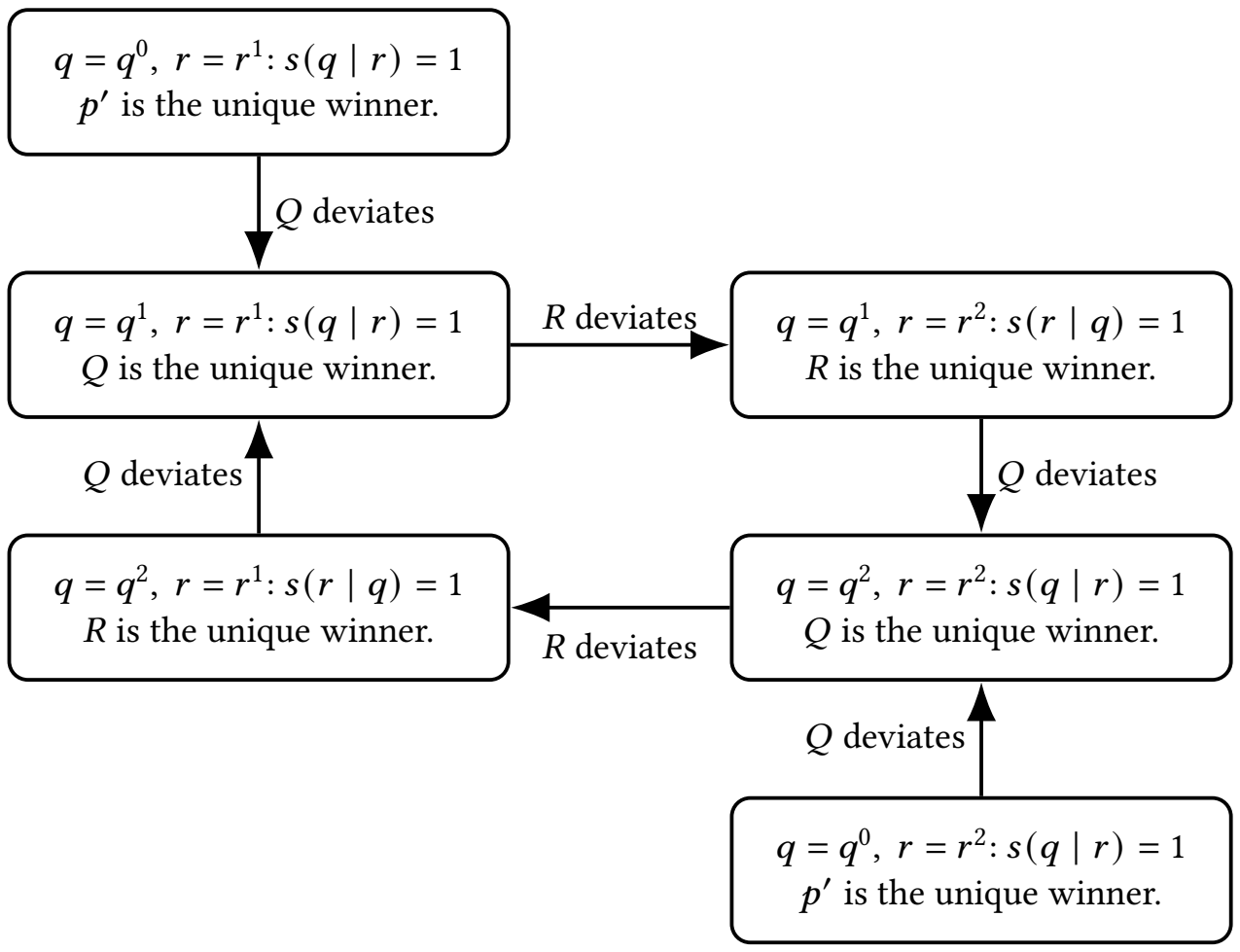
\begin{figure}
      \centering
  \resizebox{\columnwidth}{!}{
  \begin{tikzpicture}[
    box/.style={
        rectangle, rounded corners, draw=black, thick,
        minimum width=3.8cm, minimum height=1.1cm,
        align=center, font=\small
    },
    arr/.style={
        -{Latex[length=3mm]}, thick
    },
    every node/.style={font=\small}
]

\node[box] (B0) at (0,4)  {$q=q^0,\ r=r^1 $: $ s(q\mid r)=1$ \\ $p'$ is the unique winner.};
\node[box] (B1) at (0,2)  {$q=q^1,\ r=r^1 $: $ s(q\mid r)=1$ \\ $Q$ is the unique winner.};
\node[box] (B2) at (5.5,2)  {$q=q^1,\ r=r^2 $: $ s(r\mid q)=1$ \\ $R$ is the unique winner.};
\node[box] (B3) at (5.5,0)  {$q=q^2,\ r=r^2 $: $ s(q\mid r)=1$ \\ $Q$ is the unique winner.};
\node[box] (B4) at (0,0)  {$q=q^2,\ r=r^1$: $s(r\mid q)=1$ \\ $R$ is the unique winner.};
\node[box] (B5) at (5.5,-2)  {$q=q^0,\ r=r^2 $: $ s(q\mid r)=1$ \\ $p'$ is the unique winner.};

\draw[arr] (B0) -- (B1) node[midway, right] {$Q$ deviates};
\draw[arr] (B1) -- (B2) node[midway, above] {$R$ deviates};
\draw[arr] (B2) -- (B3) node[midway, right] {$Q$ deviates};
\draw[arr] (B3) -- (B4) node[midway, below,yshift=-2pt] {$R$ deviates};
\draw[arr] (B4) -- (B1) node[midway, left]  {$Q$ deviates};
\draw[arr] (B5) -- (B3) node[midway, left]  {$Q$ deviates};

\end{tikzpicture}
}
  \caption{%
    Nomination strategies for special parties~$\pmb{Q}$ and~$\pmb{R}$}
\label{fig:Copeland:strategy-cycle}
\end{figure}

  Hence, we know $p \in N$.
  In this case, (\ref{eq:Cpl:score-p})--(\ref{eq:Copeland:restscores}) show that all nominees obtain a score of at most~$s_p$.
  Therefore, if $p$ is not a unique winner, than $P$ has a Nash deviation: Nominating $p'$ secures a score of~$s_p+\alpha>s_p$, ensuring that $P$ becomes the unique winner.
  Therefore, $p$ must be the unique winner in~$\EE(N)$.
  By~(\ref{eq:Cpl:score-aj}), this implies that $C_j \cap N \neq \emptyset$ for each $j \in [m_\varPhi]$.
  Consequently, setting every literal
corresponding to a literal candidate in~$L$ that is nominated in~$N$ to true yields a satisfying truth assignment for~$\varPhi$.
This proves the correctness of our reduction.

To obtain the result for a constant number of voters, one can use the same technique as described in the proof of \Cref{thm:borda-nash} based on the 4-colorability of the graph over the set of clauses underlying~$\varPhi$.
\end{proof}
}

\subsubsection*{Maximin and Schulze}

We first focus on the special case of two voters.
Note that if $\EE$ is an election with only two voters, then~$G(\EE)$ is transitive and each existing arc has weight equal to two. This immediately implies the following observation and an algorithm to compute a Nash-stable nomination.

\begin{observation}\label{obs:2voters}
    If $|V|=2$ in an election $\EE=(C,V)$, then Schulze as well as Maximin winners of $\EE$ are the sources in $G(\EE)$.
\end{observation}

\Cref{obs:2voters} is heavily used in the following result, which establishes that a Nash-stable nomination always exists for the case of two voters, if utilities are optimistic or pessimistic.

\begin{restatable}[\linkproof{thm:2voters:opt-pess}]{theorem}{thmTwoVotersOptPess}
    \label{thm:2voters:opt-pess}
  If $\EE=(C,V,\P)$ is an election with parties with $|V|=2$, then~$\EE$ admits a Nash-stable nomination for Schulze as well as Maximin voting under optimistic or pessimistic utility functions, and such a nomination can be computed in polynomial time.
\end{restatable}
\begin{proofsketch}
    The arguments differ between optimistic and pessimistic utility functions. For space reasons, we consider only optimistic utilities here, for which Algorithm~\ref{alg:twovoters:Schulze:Maximin:optim} produces a Nash-stable nomination.

    Consider the situation when Algorithm~\ref{alg:twovoters:Schulze:Maximin:optim} for the first time chooses a nominee $s$ for party~$P$ in line~\ref{line:good_nomination}.
  Vertex~$s$ is a source in $G(\EE)$, so~$s$ is a winner of $\EE$.
  Moreover, since $G(\EE)$ is transitive, the set~$R(s)$ of vertices reachable from~$s$ is simply the set of endvertices of the arcs leaving~$s$.
  As a consequence, (i) $s$ is a winner in~$\EE(\hat{N})$ for any nomination $\hat{N} \ni s$, and (ii) no candidate in~$R(s)$ is a winner in~$\EE(\hat{N})$ if $s \in \hat{N}$.
  Therefore, candidates of~$R(s)$ as well as other members of the party containing~$s$ are removed from consideration in line~\ref{line:delete}. Note that after each execution of line~\ref{line:delete}, no candidate still in~$C$ is reachable in~$G(\EE)$ from any nominee in~$N$.
  Hence, each candidate nominated later in line~\ref{line:good_nomination} is not reachable from any candidate that had been nominated before, %
  so~it will be a winner when nominated alongside candidates of~$N$.

  When the algorithm reaches line~\ref{line:rem1}, then all the candidates are either members of parties who have already nominated a winner or they were left without any member who could be a winner (as all their members are reachable from some nominee).
  Hence, no matter whom such a party nominates, this nominee is not among the winners and so its utility is equal to~$0$.

Since utilities are optimistic,  no party can become a winner by unilaterally changing its nominated candidate, and moreover, all winning parties attain the maximum possible utility. Hence, the obtained nomination $N$ is indeed Nash-stable.
Algorithm~\ref{alg:twovoters:Schulze:Maximin:optim} can be implemented using standard graph-theoretic procedures, so the assertion of the theorem follows.
\begin{varalgorithm}{2-Opt-SchMM}
\caption{Returns a Nash-stable nomination for Schulze/Maximin elections with two voters and optimistic utilities.}
\label{alg:twovoters:Schulze:Maximin:optim}
\begin{algorithmic}[1]
\Require{An instance~$\EE=(C,V,\P)$ with $|V|=2$.}
\State Create $G(\EE)$; set $N:=\emptyset$
\ForAll{ $P\in \P$}  $\mathrm{nom}(P):=\emptyset$.\EndFor \label{line:sh-pickpp}
\While{$C\ne \emptyset$}
\State Let $s$ be a source in~$G(\EE(C))$;
\State Let $P\in \P$ be the party containing $s$;
\State Set $\mathrm{nom}(P):=s$; $N:=N\cup\{s\}$; \label{line:good_nomination}
\State $C:=C\setminus (P \cup \{c \in C\colon c \text{ is reachable  from~$s$ in $G(\EE(C))$}\})$; \label{line:delete}
\EndWhile
\ForAll{$P\in\P$}\label{line:rem1}
\If{$\mathrm{nom}(P)=\emptyset$} Choose any $p\in P$; set $N:=N\cup\{p\}$; \label{line:rem3}
\EndIf
\EndFor
\State {\bf return} $N$. \end{algorithmic}
\end{varalgorithm}
\end{proofsketch}
\prooftoappendix{thm:2voters:opt-pess}{\thmTwoVotersOptPess*}{
\begin{proof}
The arguments are different for optimistic and pessimistic utility functions.

\proofsubparagraph{Optimistic utilities.}
     In this case, Algorithm~\ref{alg:twovoters:Schulze:Maximin:optim} produces a Nash-stable nomination.

    To see this, consider the situation when Algorithm~\ref{alg:twovoters:Schulze:Maximin:optim} for the first time chooses a nominee $s$ for party~$P$ in line~\ref{line:good_nomination}.
  Vertex~$s$ is a source in $G(\EE)$, so $s$ is a winner of $\EE$.
  Moreover, since $G(\EE)$ is transitive, the set of vertices reachable from~$s$ is simply the set of endvertices of the arcs leaving~$s$.
  As a consequence, (i) $s$ is a winner of any reduced election where it is nominated, and (ii) no candidate reachable from~$s$ in~$G(\EE)$ is a winner in any election where $s$ is nominated.
  Therefore, candidates reachable from~$s$ as well as other members of the party that contains $s$ are removed from consideration in line~\ref{line:delete}. Note that at after each execution of line~\ref{line:delete}, no candidate still in~$C$ is reachable in~$G(\EE)$ from any nominee in~$N$.
  Hence, each candidate is nominated later in line~\ref{line:good_nomination} is not reachable from any candidate that had been nominated before (i.e., is contained at the point in~$N$), so $s$ will be a winner when nominated alongside candidates of~$N$.

  When the algorithm reaches line~\ref{line:rem1}, then all the candidates are either members of parties who have already nominated a winner or they were left without any member who could be a winner (as all their members are reachable from some nominee).
  Hence, no matter whom such a party nominates, this nominee is not among the winners and so its utility is equal to~$0$.

Since utilities are optimistic,  no party can become a winner by unilaterally changing its nominated candidate, and moreover, all winning parties attain the maximum possible utility. Hence, the obtained nomination $N$ is indeed Nash-stable.
Algorithm~\ref{alg:twovoters:Schulze:Maximin:optim} can be implemented using standard graph-theoretic procedures, so the assertion of the theorem follows.

\proofsubparagraph{Pessimistic utilities.}
Assume now that $\EE$ has pessimistic utilities. Consider the majority digraph~$G(\EE)$. If there are two candidates~$c$ and~$c'$ in~$C$ who are both sources in~$G(\EE)$ and belong to different parties, then we fix an arbitrary nomination~$N$ containing~$c$ and~$c'$. We claim that $N$ is Nash-stable: clearly, both~$c$ and~$c'$ are winners in~$N$, so there is no unique winner in~$\EE(N)$; moreover, no party---including the parties containing~$c$ and~$c'$---can secure a unique win by changing its nominee.

If all sources in $G(\EE)$ are contained in a single party~$P$, then we proceed as follows: we first set~$N$ to contain some candidate~$s \in P$ that is a source in~$G(\EE)$, and from every other party we pick an arbitrary candidate. Next, we check whether $P$ admits a nominee~$s'$ that defeats all nominees in~$N \setminus \{s\}$; if so, we return the nomination $N'=(N \setminus \{s\}) \cup \{s'\}$.
Observe that no party other than~$P$ can secure to be the unique winner in $\EE(N)$ or in~$\EE(N')$, because the nominee of~$P$ (that is, $s$ or~$s'$) is a winner. Moreover, if $P$ is not the unique winner in~$N$ but can become the unique winner by switching to some other nominee~$s''$, then this means that no nominee other than~$s''$ can remain undefeated in~$\EE((N \setminus \{s\}) \cup \{s''\})$, i.e., $s''$ defeats all nominees in~$N \setminus \{s\}$. Therefore, our algorithm creates some nomination~$N'$ by replacing $s$ with one such nominee (possibly~$s''$) in~$P$. Clearly, such a nomination is then Nash-stable. Hence, in either case, we find a Nash-stable nomination.
\end{proof}
}

Interestingly, under expected utilities, \Cref{thm:2voters:opt-pess} fails to hold: the following example shows that in Schulze and Maximin elections, a Nash-stable nomination may not exist even for two voters.

\begin{tcolorbox}[enhanced,breakable,colback=blue!4,colframe=blue!3,sharp corners,left=2pt,right=2pt,bottom=2pt,top=2pt]
\begin{example}
Consider an election~$\EE$ over candidates $\{a,a',b,b'\}$ with parties $A=\{a,a'\}$ and~$B=\{b,b'\}$ and two voters, $v$ and~$v'$, whose preferences are as follows:
\begin{equation*}
    v \colon a \, b \, a'\,  b' \qquad
    v' \colon a' \, b' \, a \, b.
\end{equation*}
Then the majority graph of~$\EE$ contains two arcs: $(a,b)$ and~$(a',b')$. Observe that there is no Nash-stable nomination, as demonstrated below (here, $u_A(N)$ and $u_B(N)$ denote the utilities of~$A$ and~$B$, respectively, under nomination~$N$).
    \begin{center}
    \begin{tabular}{cccc}
        \toprule
        {Nomination} & $u_A(N)$ & $u_B(N)$ & {Deviation}    \\
        \midrule
        $N=\{a,b\}$ & $1$ & $0$ & $B$ nominates~$b'$, gains $0.5$
        \\
        $N=\{a,b'\}$ & $0.5$ & $0.5$ & $A$ nominates~$a'$, gains $0.5$
        \\
        $N=\{a',b\}$ & $0.5$ & $0.5$ & $A$ nominates~$a$, gains $0.5$
        \\
        $N=\{a',b'\}$ & $1$ & $0$ & $B$ nominates~$b$, gains $0.5$
        \\
        \bottomrule
    \end{tabular}
    \end{center}
\end{example}
\end{tcolorbox}

Next, we turn our attention to the case when the number of voters is more than two, and prove a strong intractability result. Our proof relies on the following observation.

\begin{restatable}[\linkproof{prop:source-winners}]{proposition}{propsourcewinners}
\label{prop:source-winners}
Let $\EE=(C,V)$ be an election such that the set~$S$ of sources in~$G(\EE)$ is not empty, and each candidate is reachable from at least one candidate in~$S$.
Then $S$ is the set of all Schulze, Maximin, and Copeland$^{\,1}$ winners.
\end{restatable}

\prooftoappendix{prop:source-winners}{\propsourcewinners*}{
\begin{proof}
    Consider first Schulze. Note that each candidate $s \in S$ is a Schulze winner, because $\pi_{\EE}(c,s) = 0$ for every other candidate $c \in C$. Moreover, if $c$ is not in~$S$, then it is reachable from some candidate~$s' \in S$, yielding $\pi_{\EE}(s',c)>0$; however, as $s'$ is a source, we also know $\pi_{\EE}(c,s')=0$, implying that $c$ is not a Schulze winner. This proves the claim for Schulze.

    Consider now Maximin. First, each candidate $s \in S$ has $\MM_{\EE}(s)\geq |V|/2$, while every candidate $c \notin S$ has $\MM_{\EE}(c) < |V|/2$. Hence, all Maximin winners must belong to~$S$. Hence, if $|S|=1$, then the statement is clearly true. If $|S|>1$, then for each two  candidates $s$ and~$s'$ in~$S$, we know that $W_{\EE}(s,s')=W_{\EE}(s,s')=|V|/2$, implying that all candidates in~$S$ have Maximin score exactly~$|V|/2$, so again, $S$ is the set of Maximin winners, as required.

    Finally, consider Copeland$^1$.
    Observe that the score of any candidate~$c \in C$ is $\Cpl[1](c)=|C|-1-\{c'\colon c'$ defeats $c\}$; clearly, this value is $|C|-1$ for all candidates in~$S$, and less than that for all candidates not in~$S$, proving the claim.
\end{proof}
}

The next result covers Copeland$^1$, in addition to Maximin and Schulze. Together with \Cref{thm:Copeland:opt-exp,thm:Copeland:pes}, it leaves open only the complexity for Copeland$^0$ under pessimistic utilities.

\begin{restatable}[\linkproof{thm:SchMM:evenV:NPh}]{theorem}{thmSchMMevenVNPh}
\label{thm:SchMM:evenV:NPh}
    $\votingRule$-\probName{Nash-Existence} is \NPc
    for each of $\votingRule \in \{$Schulze, Maximin, Copeland$^{\,1}\}$ under optimistic, expected, or pessimistic utility functions, even if all but one party has two members, one party has three members, and the number of voters is constant.
\end{restatable}

\prooftoappendix{thm:SchMM:evenV:NPh}{\thmSchMMevenVNPh*}{

In what follows, we prove a slightly stronger result: for Maximin and Schulze elections, we can show hardness for any constant number of voters exceeding a given bound \emph{irrespective of the parity of~$|V|$}. Note that this contrasts the proof of \Cref{thm:borda-nash} which strongly relies on the number of voters being even.

\begin{theorem}
\label{thm:SchMM:evenV:NPh:strongerform}
    $\votingRule$-\probName{Nash-Existence} is \NPc
    for each of $\votingRule \in \{$Schulze, Maximin, Copeland$^{\,1}\}$ under optimistic, expected, or pessimistic utility functions, even if all but one party has two members, one party has three members, and the number of voters is any large enough even or odd constant.
    Furthermore, the result also holds for Copeland$^{\,1}$ for an even constant number of voters.
\end{theorem}

\begin{proof}
  Membership in~\NP follows from \Cref{prop:Nash-existence}; we prove \NPhness by reduction from \BalancedSat.
  The reduction relies on the same ideas as presented in \Cref{thm:borda-nash}.
  Since the proof differs considerable for even and for odd number of voters, we present them separately. First, we show the result for any even number of voters.

  \proofsubparagraph{\textbf{Even voters.}}
  Let $\varPhi$ be an input formula with $n_\varPhi$ variables $x_1, \ldots, x_{n_\varPhi}$ and $m_\varPhi$ clauses $K_1, \ldots, K_{m_\varPhi}$.
  From $\varPhi$ we construct an election  with parties~$\EE=(C,V,\P)$ as follows.
  For each variable~$x_i$, we create a \emph{variable party} $P_i=\{x_i, \ol{x}_i\}$, containing two \emph{literal candidates} corresponding to~$x_i$.
  For each clause~$K_j$, we create two \emph{clause parties}, $A_j=\{a_j^1,a_j^2\}$ and~$B_j=\{b_j^1,b_j^2\}$.
  Moreover, we additionally create two \emph{special parties}, $P=\{p,p^1,p^2\}$ and~$Q=\{q^1,q^2\}$.
  Let $L$ denote the set of candidates in variable parties (i.e., the set of all
  literal candidates), and $K=\bigcup \{A_j \cup B_j\colon j \in [m_\varPhi]\}$ the union of all clause parties.
  Furthermore, for each $j \in [m_\varPhi]$, we let $C_j$ denote the set of all literal candidates corresponding to the literals
  contained in clause~$K_j$; note that $C_j$ is a set of three candidates in the constructed election $\EE$ who do not form a party.

  To define~$V$, we create three \emph{clause voters},~$v_j^1$, $v_j^2$, and~$v_j^3$, for each clause~$K_j$; three \emph{special voters},~$u^1$, $u^2$, and~$u^3$; and two \emph{tuning voters}~$w_1$ and~$w_2$.
  We further create a \emph{twin} for each of these voters, denoting by~$\hat v$ the twin of voter~$v$.
  The preferences of the clause voters are the same as in (\ref{eq:pref-borda-clause-voters}), the preferences of the special voters are the same as in~(\ref{eq:pref-Borda-special-voters}), and the preferences of the tuning voters are as follows:
  \begin{align*}
      w_1 &:
        p \, \ora{L \cup Q} \,
        \ora{K \cup \{p^1,p^2\}};
        \\
      \hat{w}_1 &:
        \ola{K \cup \{p^1,p^2\}} \, p \, \ola{L \cup Q};
        \\
      w_2 &:
        p^1 \, p^2 \, \ora{L \cup K} \,
        \ora{Q \cup \{p\}};
        \\
      \hat{w}_2 &:
        \ola{Q \cup \{p\}} \, p^2 \, p^1 \, \ola{L \cup K}.
  \end{align*}
  Note that the number of voters is $(6m_\varPhi+10)$.

  Then the majority digraph $G(\EE)$ has the following arcs:
  \begin{itemize}
  \item a four-cycle containing arcs $(a_j^1,b_j^1)$, $(b_j^1,a_j^2)$,  $(a_j^2,b_j^2)$, and~$(b_j^2,a_j^1)$, for each $j \in [m_\varPhi]$;
  \item a four-cycle containing arcs $(p^1,q^1)$, $(q^1,p^2)$,  $(p^2,q^2)$, and~$(q^2,p^1)$;
  \item arcs from $p$ to candidate in $L \cup Q \cup  \{p^1,p^2\}$;
  \item arcs from~$C_j$ to each candidate in~$A_j \cup B_j$, for each $j \in [m_\varPhi]$;
  \item arcs from $p^1$ and from $p^2$ to each candidate in $L \cup K$.
  \end{itemize}

  Consider now some nomination~$N$. We distinguish between two cases, depending on whether $p \in N$ or not.

  \begin{description}
      \item[Case A: $p \in N$.]
      Note that $p$ is a source in $G(\EE(N))$, and it defeats all nominees in~$L \cup Q$. Moreover, for each~$j \in [m_\varPhi]$, if $C_j \cap N=\emptyset$, then exactly one of the two nominees in $N \cap (A_j \cup B_j)$ is a source in~$G(\EE(N))$, defeating the other, whereas if $C_j \cap N \neq \emptyset$, then none of them is a source. Hence, by \Cref{prop:source-winners}, the set of winners contains~$p$ as well as one candidate in~$A_j \cup  B_j$ for each~$j$ for which $C_j \cap N=\emptyset$.
      \item[Case B: $p \notin N$.]
      On the one hand, if the nominee of~$P$ defeats the nominee of~$Q$, then it is the unique winner due to \Cref{prop:source-winners}, since it defeats every other nominee.
      On the other hand, if the nominee~$q^i$ of~$Q$ defeats the nominee~$p^h$ of~$P$, then  every nominee other than~$q^i$ is reachable from~$q^i$ via~$p^j$, so
      by  \Cref{prop:source-winners}, $q^i$ is the unique winner.
  \end{description}

  We can now prove the correctness of our reduction.
  \begin{claim}
  \label{clm:SchMM-reduction-correctness}
      $\varPhi$ is satisfiable if and only if $\EE$ admits a Nash-stable  nomination under all three utility models.
  \end{claim}

  \begin{claimproof}
  First, assume that $\varPhi$ is satisfiable. Given a satisfying truth assignment for~$\varPhi$, let $N$ contain all literal candidates corresponding to true literals, as well as~$p$, and an arbitrary nominee from each remaining party. Notice that $C_j \cap N\neq \emptyset$ for each $j \in [m_\varPhi]$, because each clause $K_j$ contains a true literal. Hence, by Case~A above, the election~$\EE(N)$ has $p$ as its unique winner. Moreover, this remains true irrespective of the nominations form clause parties or from~$Q$. We also know that no literal candidate can become a winner under any nomination.
  Hence, no party can become a winner by a deviation and, thus, $N$ is Nash-stable under all utility functions.

  Assume now that $N$ is a Nash-stable nomination. We claim that $p$ must be the unique winner in~$N$. First, if $p \notin N$, then the non-winning party in~$\{P,Q\}$ can become the unique winner by switching its nominee to the one that defeats the current unique winner (a candidate in~$\{p^1,p^2,q^1,q^2\}$). Hence, $N$ is not Nash-stable, a contradiction. Thus, we know $p \in N$. Assume for the sake of contradiction that $p$ is not a unique winner. In this case, $P$ can switch to nominating its candidate in~$\{p^1,p^2\}$ who
  defeats the nominee of~$Q$ in~$N$; this makes $P$ the unique winner, and thus yields a Nash deviation under pessimistic or expected utilities.

  Under optimistic utilities, consider some winning party~$A_j$ or~$B_j$ for some $j$ (since we assumed that $p$ is not the unique winner, such a party exists). Then the non-winning party in~$\{A_j,B_j\}$ can switch to its candidate which defeats the winning nominee in~$(A_j \cup B_j) \cap N$; this secures a win for the deviating party---which was not winning in~$\EE(N)$---and, hence, yields a Nash deviation under optimistic preferences, a contradiction.

  This proves that $p$ must be the unique winner in~$\EE(N)$.
  By Case~A, it follows that for each~$j \in [m_\varPhi]$, there exists some literal candidate in~$C_j$ nominated in~$N$. Therefore, the truth assignment that sets each literal whose corresponding candidate is in~$N$ to true satisfies~$\varPhi$.
  \end{claimproof}

  \proofsubparagraph{\textbf{Odd voters.}}
  Next, we modify the election~$\EE$ constructed in the previous reduction.
  The set~$C$ of candidates is the same as in~$\EE$, except for the addition of a single candidate~$x$ that forms a singleton party. The set of voters will again contain the six clause voters for each $j \in [m_\varPhi]$ with preferences as in~(\ref{eq:pref-borda-clause-voters}),
  as well as the six special voters with preferences as in~(\ref{eq:pref-Borda-special-voters}).
  Additionally, we create the following six \emph{tuning voters}:
  \begin{align*}
      w_1 &:
        p \, \ora{L \cup Q} \,
        \ora{K \cup \{p^1,p^2,x\}};
        \\
      \hat{w}_1 &:
        \ola{K \cup \{p^1,p^2,x\}} \, p \, \ola{L \cup Q};
        \\
      w_2 &:
        p^1 \, p^2 \, \ora{L \cup K} \,
        \ora{Q \cup \{p,x\}};
        \\
      \hat{w}_2 &:
        \ola{Q \cup \{p,x\}} \, p^2 \, p^1 \, \ola{L \cup K}.
        \\
      w_3 &:
        \ora{L \cup K} \, x \, \ora{P \cup Q};
        \\
      \hat{w}_3 &:
        \ola{P \cup Q} \, \ola{L \cup K} \, x.
  \end{align*}
  Furthermore, this time we create a copy for each of these voters, so that the induced arc in the weighted majority digraph has weight~$4$.
  Finally, we introduce a single \emph{guard voter}~$z$:
  \[
  z: x \, p \,\, \ora{K}\, \ora{C' \setminus K \cup \{x,p\}}.
  \]

  Let $\EE=(C,V,\P)$ denote the constructed election.
  Notice that all arcs in the majority digraph of the election~$(C,V \setminus \{x\})$ have weight~$4$, and thus, as a result of adding voter~$x$, all such arcs will have a weight in~$\{3,5\}$.
  Therefore, the majority digraph has the following arcs:
  \begin{itemize}
  \item a four-cycle containing arcs $(a_j^1,b_j^1)$, $(b_j^1,a_j^2)$,  $(a_j^2,b_j^2)$, and~$(b_j^2,a_j^1)$, for each $j \in [m_\varPhi]$, with weights in $\{3,5\}$;
  \item a four-cycle containing arcs $(p^1,q^1)$, $(q^1,p^2)$,  $(p^2,q^2)$, and~$(q^2,p^1)$, with weights in $\{3,5\}$;
  \item arcs from $p$ to candidate in $L \cup Q \cup  \{p^1,p^2\}$, with arc weights in $\{3,5\}$;
  \item arcs from~$C_j$ to each candidate in~$A_j \cup B_j$, for each $j \in [m_\varPhi]$, with weights in $\{11,13\}$;
  \item arcs from $p^1$ and from $p^2$ to each candidate in $L \cup K$, with weights in $\{3,5\}$;
  \item arcs from each candidate in~$L \cup K$ to~$x$, with weight~$3$;
  \item arcs from~$x$ to each candidate in~$P \cup Q$ of weight~$1$;
  \item arcs from~$p$ to each candidate in~$K$ of weight~$1$;
  \item for any candidate pair~$(c,c')$ not yet mentioned, there is an arc between them with weight~$1$.
  \end{itemize}

  We now prove the correctness of our reduction; recall that we only consider the Schulze and Maximin voting rules here.
  To begin with, we characterize the set of winners in a reduced election.
  Notice that for each $j \in [m_\varPhi]$, parties~$A_j$ and~$B_j$ nominate one nominee each, and one of them defeats the other (with margin in~$\{3,5\}$); let us call this the \emph{leader of $A_j \cup B_j$} in the given nomination~$N$. Similarly, if $p$ is not nominated in~$N$, then the nominee in~$(P \cup Q) \cap N$ defeating the other is the \emph{leader of~$P \cup Q$} in~$N$.
  \begin{claim}
  \label{clm:SchMM-odd-voters-winningset}
    For any nomination~$N$, then the set~$W$ of Maximin winners coincides with Schulze winners in~$\EE(N)$; moreover,
    \begin{itemize}
    \item if $p \in N$, then $W$ contains~$p$ and all nominees in~$K^\star=\{c: c$ is the leader of~$A_j \cup B_j$ for some $j \in [m_\varPhi]$ where $C_j \cap N =\emptyset\}$;
    \item if $p \notin N$, then $W$ is a singleton containing the leader of~$P \cup Q$.
    \end{itemize}
  \end{claim}

  \begin{claimproof}
      First, note that there are no sources in~$G(\EE(N))$: nominees in~$K \cup L$ have an incoming arc from~$p^1$ or from~$p^2$ when these are nominated, and from~$p$ otherwise. Candidates in~$P \cup Q$ have an incoming arc from~$x$, whereas~$x$ has incoming arcs from~$K \cup L$.

    Consider now Maximin.
      Since there are no sources in~$G(\EE)$, the Maximin score of each candidate is at most~$\lfloor |V|/2 \rfloor$, and this threshold is reached by some candidate~$c$ whenever the maximum weight of arcs entering~$c$ in~$G(\EE(N))$ is~$1$.

      If $p \in N$, then the unique arc entering~$p$ is from~$x$ and has weight, so $\MM_{\EE(N)}(x)=\lfloor |V|/2 \rfloor$. If, additionally $C_j \cap N=\emptyset$ for some~$j \in [m_\varPhi]$, then the only arc entering the leader of~$A_j \cup B_j$ is from~$p$ and has weight~$1$; thus, $W \supseteq K^\star$. Let us show that every other nominee in~$N$ has an incoming arc of weight at least~$3$. This holds for all nominees in~$L \cup Q$ via an arc from~$p$, and it holds for~$x$ via the arcs from~$K \cup L$, and a nominee in $A_j \cup B_j$ for some~$j  \in [m_\varPhi]$ (but not in~$K^\star$) it holds either via the arc from the leader of this set, or via the arc from some nominee in~$C_j \cap N$. This proves that if $p \in N$, then $W=\{p\} \cup (N \cap K^\star)$.

      If $p \notin N$, then the leader of~$P \cup Q$ has a unique incoming arc from~$x$ with weight~$1$, and therefore has Maximin score~$\lfloor |V|/2 \rfloor$, proving that it is a Maximin winner. As in the previous case, we can show that every other nominee has an incoming arc of weight at least~$3$, preventing it from becoming a winner.
      First, the nominee in~$\{p^1,p^2\} \cap N$ sends an arc to each candidate in~$L \cup K$, who in turn sends such an arc to~$x$. This leaves only the nominee in~$(P \cup Q) \cap N$ that is not the leader of~$P \cup Q$ but, instead, is defeated by the leader with a margin at least~$3$. This shows that $W$ indeed only contains the leader of~$P \cup Q$, proving the claim for Maximin.

      Consider now Schulze. First, note that since all arcs in~$\EE(N)$ entering a nominee in~$W$ have weight~$1$, we know $\pi_{\EE}(c',c_w) \leq 1$ for each $c_w \in W$ and $c' \in N \setminus \{c_w\}$. If $p \in N$, then $p$ directly defeats every other nominee; moreover, the nominees in~$K^\star$ have a beatpath to~$p$ via~$x$, showing that $\pi_{\EE(N)}(c_w,c')\geq 1$ for all~$c_w \in W$ and $c' \in N \setminus \{c_w\}$. Thus, the nominees in~$W$ are indeed Schulze winners in this case.
      If $p \notin N$, then either the leader of~$P \cup Q$ is in~$\{p^1,p^2\}$, or defeats the nominee of~$P$ in~$\{p^1,p^2\}$. Since $p^1$ and~$p^2$ defeat every nominee in~$L \cup K$ who, in turn defeat~$x$, we get that the leader of~$P \cup Q$ has a beatpath to every other nominee. This shows that nominees in~$W$ are Schulze winners in both cases (irrespective of whether $p \in N$).

      It remains to see that no nominee in~$N \setminus W$ is a Schulze winner.
      First assume $p \in N$. Since $p$ has a beatpath of strength at least~$3$ to each candidate in~$L \cup Q$, and also to~$x$ via nominees of~$L$, but no nominee has a beatpath of strength~$3$ to~$p$, we know that no nominee in~$L \cup Q \cup \{x\}$ is a Schulze winner. Consider now some $j \in [m_\varPhi]$. If $C_j \cap N \neq \emptyset$, then all nominees in~$C_j \cap N$ have a beatpath of strength at least~$11$ to all nominees in~$A_j \cup B_j$, but not vice versa. If $C_j \cap N \emptyset$, the the leader of~$A_j \cup B_j$ has a beatpath to the other nominee in~$A_j \cup B_j$, but there are no beatpaths of strength~$3$ to this leader. In either case, we obtain that no nominee outside~$W$ can be a Schulze winner.

      Assume now $p \notin N$. Then the leader of~$P \cup Q$ has a beatpath of strenght~$3$ to each candidate in~$L \cup K$ (possibly via an arc to~$p^1$ or~$p^2$), and hence, also to~$x$. Since there is no beatpath of strength~$3$ to the leader of~$P \cup Q$, it is the unique Schulze winner in~$\EE(N)$.
  \end{claimproof}

  Due to \Cref{clm:SchMM-odd-voters-winningset}, the correctness of the reduction follows by the same arguments presented in \Cref{clm:SchMM-reduction-correctness}.

\proofsubparagraph{\bf Constant number of voters.}
  It remains to see that both reductions can be modified so as to ensure that the number of voters is constant: this can be done by applying the same technique as in the proof of \Cref{thm:borda-nash}, partitioning the clauses of~$\varPhi$ into four color classes, and replacing the $6m_\varPhi$ clause voters with three pairs of condensed clause voters per color class, yielding $34$ voters in total for the first reduction, and $2\cdot 36+1=73$ in the second reduction.
\end{proof}
}

\section{Approval Voting}
\label{sec:approvalVoting}

In \emph{Approval Voting}~\cite{bra-fis:j:approval-voting,bra-fis:b:approval-voting} (which differs from $c$-Approval), voters express their preferences by approval vectors.
Let $(C, V)$ be an election with a fixed order of the candidates, say $C = \{c_1, \dots, c_m\}$.
Approval vectors in $V$ are of the form $(\alpha_1, \cdots, \alpha_m)$, with $\alpha_i \in \{0,1\}$ for $i \in [m]$, where a value of $\alpha_i = 1$ indicates that this voter approves of~$c_i$, and $\alpha_i = 0$ indicates that this voter disapproves of~$c_i$.
For each $c_i \in C$, the \emph{approval score of~$c_i$}, denoted by $\ascore_{(C,V)}(c_i)$, is the number of votes in $V$ with $\alpha_i = 1$.
All candidates with the highest approval score are the \emph{approval winners} of the election.
Since approval winners can be determined in polynomial time, verifying Nash stability is in~\Poly for Approval Voting, under optimistic, pessimistic, and expected utility functions.

The following observation shows an important property of Approval Voting for the reduced election resulting from nominations in an election with parties.

\begin{observation}
  For any election with parties $(C,V,\P)$, for any two distinct nominations $N,M \subseteq C$, and for any candidate $c \in C$ with $c \in N \cap M$, it holds that $\ascore_{(N,V)}(c) = \ascore_{(M,V)}(c)$.
    \label{obs-ascore-independent}
\end{observation}

In light of \Cref{obs-ascore-independent}, which directly follows from the definition of approval score, we will use $\ascore_{\EE}(c)$ to refer to the approval score of $c$ in every reduced election of any election with parties %
in which $c$ is nominated.

We now study \textsc{Nash-Existence} for Approval Voting in our three models of utility functions.

\begin{theorem}
    \label{thm-optimistic-Approval-existence-always-yes}
    For any party election $\EE$, there exists at least one Nash-stable nomination, and we can find it in polynomial time, regardless of whether we use optimistic, pessimistic, or expected utilities.
\end{theorem}
\begin{proof}
    Let $\EE=(C,V,\P)$ be an election with parties.
  Construct a nomination $N^\star$ as follows:
  Select one so-called \textit{top-candidate}~$p^\star_i$ for each party $P_i \in \P$ %
  fulfilling $\ascore_{\EE}(p^\star_i) \geq \ascore_{\EE}(c)$ for every $c \in P_i$. %
  If $\P$ consists of one party only, it is clear that $N^\star$ is Nash-stable under any of the three utility models, as nominating a candidate other than $p^\star_i$ cannot increase the utility of the party in~$\P$.
  Therefore, we may assume that $\P$ contains at least two parties.

    We show that $N^\star$ is Nash-stable under expected utilities; by \Cref{obs:expected-implies-others}, this proves that $N^\star$ is Nash-stable under optimistic and under pessimistic utility functions as well.

    For a contradiction, assume that $N^\star$ is not Nash-stable.
    Thus, there is a party $P_j \in \P$ that can increase its utility by unilaterally deviating from the nomination~$N^\star$.
    We distinguish two cases:

    \begin{description}%
    \item[Case 1:] $\boldsymbol{g_j(N^\star) = 0.}$
    This means that $P_j$'s nominee $p^\star_j$ in $N^\star$ is not an approval winner, but there is another candidate~$c_j$ in~$P_j$ who wins if nominated instead of~$p^\star_j$, i.e., is a winner in~$\EE(N)$ where $N = (N^\star\setminus \{p^\star_j\}) \cup \{c_j\}$.
    Let $c_w \in C \setminus P_j$ be an approval winner in~$\EE(N^\star)$.
    Since $p^\star_j$ does not win $\EE(N^\star)$, $\ascore_{\EE}(p^\star_j) < \ascore_{\EE}(c_w)$.
    By definition, candidate~$c_w$ also participates in~$\EE(N)$ where candidate $c_j$ wins, implying $\ascore_{\EE}(c_j) \geq \ascore_{\EE}(c_w)$.
    It follows that $\ascore_{\EE}(p^\star_j) < \ascore_{\EE}(c_j)$, which contradicts the assumption that party~$P_j$ nominated its top-candidate in~$N^\star$.
\smallskip

    \item[Case 2:] $\boldsymbol{g_j(N^\star) > 0.}$
      This means that $P_j$'s nominee $p^\star_j$ in $N^\star$ is an approval winner in~$\EE(N^\star)$, but there is at least one other approval winner in it.
      Since $P_j$ can increase its utility by unilaterally deviating from the nomination~$N^\star$, there is a candidate $c_j \neq p^\star_j$ in $P_j$ such that $c_j$  is an approval winner of the reduced election $\EE(N)$ with $N = (N^\star \setminus \{p^\star_j\}) \cup \{c_j\}$ and there are fewer approval winners in~$\EE(N)$ than in~$\EE(N^\star)$.
      Then there exists a candidate $c_w \in C \setminus P_j$ in $N^\star \cap N$ that is an approval winner in~$\EE(N^\star)$ but not in~$\EE(N)$.
      Since both $c_w$ and $p^\star_j$ are approval winners in~$\EE(N^\star)$, $\ascore_{\EE}(c_w) = \ascore_{\EE}(p^\star_j)$.
      Since $c_w$ is not an approval winner in~$\EE(N)$ but $c_j$ is an approval winner in~$\EE(N)$, we have $\ascore_{\EE}(c_w) < \ascore_{\EE}(c_j)$.
      Hence, $\ascore_{\EE}(p^\star_j) < \ascore_{\EE}(c_j)$, which contradicts the assumption that $P_j$ nominated a top-candidate in~$N^\star$.
    \end{description}
    Therefore, $N^\star$ is Nash-stable under all three utility models.
\end{proof}

\section{Conclusions}

Building on \citet{fal-kaz-lis-sch-tur:c:computing-equilibrium-nominations}, we studied Nash-stable nominations in elections with parties. For all considered ordinal rules, Nash-stable nominations may fail to exist, and deciding whether one exists is \NPc, even in fairly restricted settings.
For Approval Voting, by contrast, a Nash-stable nomination always exists and can be found efficiently.
Interestingly, in every case we settled, the complexity was the same under all three utility models.

Several questions remain open. Most immediately, our analysis leaves a few cases unresolved. The most intriguing one is the two-voters case of Schulze and Maximin under expected utilities. We discovered that, unlike for optimistic and pessimistic utilities, Nash-stable nominations are not guaranteed to exist here. Is \probName{Schulze\nobreakdash-Nash-Existence} \NPc in this case, or is there a polynomial algorithm? Resolving this might reveal a rule whose complexity depends on the utility model, which would be very interesting.
Beyond these cases, a natural next step is to study parameterized complexity. As our intractability results often hold already for constant party size and a constant number of voters, the number of parties is the natural parameter to study next.
Finally, while Nash-stable nominations may fail to exist, \emph{mixed equilibria}, in which parties randomize over their candidates, always exist~\cite{nas:j:noncooperative-games}. Thus, it is natural to ask how hard they are to compute. Perhaps the Random Serial Dictators were onto something after all\ldots

\begin{acks}
    This work was supported in part by Deutsche Forschungsgemeinschaft under DFG research grant RO\nobreakdash-1202/21\nobreakdash-2 (project 438204498), by the National Science Centre, Poland, UMO-2025/58/A/ST6/00371, and by the European Union under the project Robotics and advanced industrial production (reg. no. CZ.02.01.01/00/22\_008/0004590). Ildikó Schlotter is supported by the National Research, Development and Innovation Office of Hungary under its National Research Excellence Programme (STARTING grant 155632).
    Katarína Cechlárová was supported by the Slovak Research and Development Agency under contract No. APVV-25-0144 and grant VEGA No. 1/0585/24.
\end{acks}

\balance
\bibliographystyle{ACM-Reference-Format}
\bibliography{articles}

\ifshort
\else

\begin{appendices}
\crefalias{section}{appendix}
\crefalias{subsection}{appendix}
\crefalias{subsubsection}{appendix}

\clearpage
\appendixtext
\end{appendices}
\fi 

\end{document}